\documentclass[10pt,letterpaper]{article}

\usepackage[T1]{fontenc}
\usepackage[utf8]{inputenc}
\usepackage{lmodern}
\usepackage[margin=0.92in]{geometry}
\usepackage{microtype}
\usepackage{amsmath,amssymb,amsthm,mathtools}
\usepackage{booktabs}
\usepackage{array}
\usepackage{enumitem}
\usepackage{placeins}
\usepackage{xcolor}
\usepackage{tcolorbox}
\tcbuselibrary{skins,breakable}
\usepackage[hypertexnames=false]{hyperref}
\usepackage{listings}

\lstdefinelanguage{Lean4}{
  morekeywords={import,namespace,end,section,noncomputable,structure,def,abbrev,theorem,lemma,instance,where,let,in,do,match,with,if,then,else,fun,by,open,rfl},
  sensitive=true,
  morecomment=[l]{--},
  morecomment=[s]{/-}{-/},
  morestring=[b]",
}

\lstdefinestyle{lean4style}{
  language=Lean4,
  basicstyle=\ttfamily\scriptsize,
  keywordstyle=\bfseries\color{inknavy},
  commentstyle=\itshape\color{black!55},
  backgroundcolor=\color{algbg},
  frame=single,
  rulecolor=\color{boxframe},
  framesep=4pt,
  breaklines=true,
  columns=fullflexible,
  keepspaces=true,
  showstringspaces=false,
  literate=
    {ℕ}{{$\mathbb{N}$}}1
    {ℝ}{{$\mathbb{R}$}}1
    {ℚ}{{$\mathbb{Q}$}}1
    {≤}{{$\le$}}1
    {≥}{{$\ge$}}1
    {≠}{{$\ne$}}1
    {∧}{{$\land$}}1
    {∨}{{$\lor$}}1
    {→}{{$\to$}}1
    {↔}{{$\leftrightarrow$}}1
    {∀}{{$\forall$}}1
    {∃}{{$\exists$}}1
    {∈}{{$\in$}}1
    {×}{{$\times$}}1
    {∑}{{$\sum$}}1
    {∏}{{$\prod$}}1
    {ℓ}{{$\ell$}}1
    {σ}{{$\sigma$}}1
    {μ}{{$\mu$}}1
    {⟨}{{$\langle$}}1
    {⟩}{{$\rangle$}}1
    {₀}{{$_0$}}1
    {₁}{{$_1$}}1
    {₂}{{$_2$}}1
    {₃}{{$_3$}}1
    {↓}{{$\downarrow$}}1
}

\definecolor{inknavy}{RGB}{20, 48, 92}
\definecolor{accentblue}{RGB}{32, 84, 147}
\definecolor{boxbg}{RGB}{246, 248, 252}
\definecolor{boxframe}{RGB}{195, 208, 228}
\definecolor{algbg}{RGB}{250, 251, 253}

\hypersetup{
  colorlinks=true,
  linkcolor=inknavy,
  citecolor=accentblue,
  urlcolor=accentblue,
  pdftitle={A 5/6-Approximation Algorithm for General Weighted MAX-SAT},
  pdfauthor={Bowen Deng}
}

\DeclareRobustCommand{\code}[1]{%
  \ifmmode\text{\normalfont\ttfamily\small #1}%
  \else{\normalfont\ttfamily\small\def\_{\textunderscore\allowbreak}#1}\fi}

\newcommand{\MAXSAT}{\textnormal{\textsc{Max-Sat}}}
\newcommand{\MAXtwoSAT}{\textnormal{\textsc{Max-2Sat}}}
\newcommand{\OPT}{\operatorname{OPT}}
\newcommand{\SDP}{\operatorname{SDP}}
\newcommand{\SDPHW}{\operatorname{SDP}_{\mathrm{HW}}}
\newcommand{\poly}{\operatorname{poly}}
\newcommand{\sign}{\operatorname{sign}}
\newcommand{\parent}{\operatorname{parent}}
\newcommand{\rank}{\operatorname{rank}}
\newcommand{\cs}{\operatorname{cs}}
\newcommand{\sn}{\operatorname{sn}}
\newcommand{\PerpGW}{\mathrm{PerpGW}}
\newcommand{\NoisyRotGW}{\mathrm{NoisyRotGW}}
\newcommand{\R}{\mathbb{R}}
\newcommand{\Z}{\mathbb{Z}}

\newcommand{\E}{\mathbb{E}}
\newcommand{\Prob}{\Pr}

\newtheoremstyle{uprightthm}%
  {8pt plus 2pt minus 1pt}%
  {8pt plus 2pt minus 1pt}%
  {\normalfont}%
  {}%
  {\bfseries\color{inknavy}}%
  {.}%
  {0.5em}%
  {\thmname{#1}\thmnumber{ #2}\thmnote{ {\normalfont\color{black!75}(#3)}}}

\theoremstyle{uprightthm}
\newtheorem{theorem}{Theorem}[section]
\newtheorem{lemma}[theorem]{Lemma}
\newtheorem{proposition}[theorem]{Proposition}
\newtheorem{corollary}[theorem]{Corollary}

\newtcolorbox{mainbox}{
  enhanced,
  breakable,
  colback=boxbg,
  colframe=accentblue!75!black,
  boxrule=0pt,
  borderline west={2.6pt}{0pt}{accentblue},
  arc=1.5pt,
  left=9pt, right=9pt, top=6pt, bottom=6pt,
  before skip=8pt, after skip=8pt
}

\newtcolorbox{algbox}[1]{
  enhanced,
  colback=algbg,
  colframe=boxframe,
  boxrule=0.7pt,
  arc=2pt,
  left=10pt, right=10pt, top=7pt, bottom=7pt,
  fonttitle=\bfseries\small\color{inknavy},
  colbacktitle=boxbg,
  coltitle=inknavy,
  attach boxed title to top left={xshift=8pt,yshift*=-\tcboxedtitleheight/2},
  boxed title style={colframe=boxframe, boxrule=0.7pt, arc=1.5pt, left=6pt, right=6pt, top=2pt, bottom=2pt},
  title={#1},
  before skip=10pt, after skip=10pt
}

\title{\textbf{\color{inknavy}A $5/6$-Approximation Algorithm for\\ General Weighted \MAXSAT{}}}
\author{%
  {\large Bowen Deng}\\[3pt]
  {\normalsize\color{black!80} Google DeepMind}\\[1.5pt]
  {\small\href{mailto:bowendeng@google.com}{\texttt{bowendeng@google.com}}}%
}
\date{\small\color{black!65} December 2026}

\begin{document}

\maketitle

\begin{abstract}
General Weighted \MAXSAT{} is a fundamental combinatorial optimization problem, yet the best rigorously proved approximation ratio for arbitrary mixed clause lengths has stood at $0.7968$ since Avidor, Berkovitch, and Zwick~(2005).
Stronger conjectured bounds rely on threshold rounding functions (such as the bivariate normal $\Phi_2$) whose worst-case behavior across all clause lengths remains unproven.

In this work, we improve this proved bound with two semidefinite-programming (SDP) rounding algorithms whose analyses use only pairwise $\arccos/\pi$ geometry and require no unproven conjectures:
\begin{itemize}[leftmargin=1.5em,itemsep=2pt]
  \item \emph{Part~I (Self-contained $4/5$-approximation, Theorem~\ref{thm:human45}).} We introduce a small SDP relaxation and a two-branch rounding scheme that achieves an expected approximation ratio of at least $0.801 > 4/5$. The analysis is self-contained and reduces to a small number of explicit single-variable endpoint checks, without vector rotations, lookup tables, or computer-assisted branch-and-bound search.
  \item \emph{Part~II (Lean-verified $5/6$-approximation, Theorem~\ref{thm:main56}).} Using the Hunter--Worsley spanning-tree relaxation and a three-branch rounding scheme, we improve the proved approximation ratio to at least $0.833334 > 5/6$. The proof combines three structural theorems with $150{,}992$ exact-integer certificates checked inside Lean~4's kernel.
\end{itemize}
Both algorithms derandomize into deterministic polynomial-time exact $4/5$- and $5/6$-approximations on rational-weighted instances without $-\varepsilon$ loss.
Finally, both main expected-ratio theorems (over real weights $w_j \in \mathbb{R}_{\ge 0}$) are machine-checked in Lean~4.27.0 using only standard axioms and without \code{sorry} or \code{native\_decide}. Part~I is formalized as \code{MaxSat45.lean} + \code{Verify45.lean} and Part~II as a modular Lake package (\code{MaxSat56.lean} + $37$ submodules in \code{MaxSat56/}) + \code{Verify56.lean} (with the complete trusted specifications and entry points reproduced verbatim in Appendix~\ref{app:audit}); every file has been compiled directly end-to-end via \code{lake build} (\code{EXIT 0}; Section~\ref{sec:poly-lean}), and the full Lean and Python verification package will be made publicly available in a forthcoming companion release.
\end{abstract}

\section{Introduction}
\label{sec:intro}

In \emph{General Weighted \MAXSAT{}}, we are given $n$ Boolean variables $x_1, \dots, x_n \in \{\mathrm{false}, \mathrm{true}\}$ and a list $F = ((C_1, w_1), \dots, (C_M, w_M))$ of $M$ non-empty disjunctive clauses $C_j = \ell_{j,1} \lor \dots \lor \ell_{j,k_j}$ over distinct variables with arbitrary mixed clause lengths $k_j \ge 1$ and arbitrary non-negative real weights $w_j \ge 0$.
(Duplicate literals in a clause may be merged, and tautological clauses containing both $x_i$ and $\neg x_i$ are trivially satisfied.)
For a truth assignment $\sigma \in \{\mathrm{false}, \mathrm{true}\}^n$, let $\mathrm{satWeight}(F, \sigma) = \sum_{j=1}^M w_j \cdot \mathbf{1}[C_j(\sigma) = \mathrm{true}]$, and define
\[
  \OPT(F) \;=\; \max_{\sigma \in \{\mathrm{false}, \mathrm{true}\}^n} \mathrm{satWeight}(F, \sigma).
\]

Approximating General Weighted \MAXSAT{} across arbitrary mixed clause lengths has been extensively studied since Goemans and Williamson achieved $3/4$ via linear-programming rounding~\cite{GW94} and $0.7584$ via semidefinite-programming rounding~\cite{GW95}.
Subsequent work by Asano and Williamson~\cite{AW02} ($0.7846$), Asano~\cite{Asano06} ($0.7877$), and Avidor, Berkovitch, and Zwick~\cite{ABZ05} improved the proved ratio to $0.7968$; the authors of~\cite{ABZ05} also conjectured a ratio of $0.8434$ for a threshold-rounding variant, which remains open because rigorously verifying its worst case (involving the bivariate normal CDF $\Phi_2$ across arbitrary clause lengths $k$) has so far resisted proof and is supported only by numerical evaluation.
Table~\ref{tab:history} summarizes this progression.

\begin{table}[t]
\centering
\footnotesize
\setlength{\tabcolsep}{7pt}
\begin{tabular}{@{}lcc@{}}
\toprule
Algorithm & Relaxation & Proved Ratio \\
\midrule
Goemans--Williamson~\cite{GW94} & LP & $0.7500$ ($3/4$) \\
Goemans--Williamson~\cite{GW95} & SDP & $0.7584$ \\
Asano--Williamson~\cite{AW02} & SDP & $0.7846$ \\
Asano~\cite{Asano06} & SDP & $0.7877$ \\
Avidor--Berkovitch--Zwick~\cite{ABZ05} & SDP & $0.7968$ \\
\midrule
Part~I (Theorem~\ref{thm:human45}) & $\SDP_{4/5}$ ($O(M)$ constraints) & $0.801 > 4/5$ \\
Part~II (Theorem~\ref{thm:main56}) & $\SDPHW$ (spanning-tree) & $0.833334 > 5/6$ \\
\bottomrule
\end{tabular}
\caption{Rigorously proved approximation ratios for General Weighted \MAXSAT{} across arbitrary mixed clause lengths $k \ge 1$, requiring no unproven conjectures (excluding the unproved $0.8434$ threshold-rounding ratio conjectured in~\cite{ABZ05}, which relies on $\Phi_2$ and remains open). Both of our rounding algorithms and ratio analyses use $\arccos/\pi$ pairwise geometry without $\Phi_2$ threshold functions (2D $\Phi_2$ quadrature is used only inside deterministic Mahajan--Ramesh derandomization in Section~\ref{sec:poly-lean}) and are machine-checked in Lean~4 (\code{Verify45.lean}, \code{Verify56.lean}).}
\label{tab:history}
\end{table}

\begin{mainbox}
\begin{theorem}[Part~I: Self-Contained $4/5$-Approximation; \code{Audit45.explicitAlg45\_rounding\_801}]
\label{thm:human45}
For every General Weighted \MAXSAT{} formula $F$ over $n$ variables and every feasible solution $\mathrm{sol} = (v_0, v_1, \dots, v_n, z)$ of the explicit $O(M)$-constraint relaxation $\SDP_{4/5}(F)$ (Section~\ref{sec:part1}), the two-branch zero-rotation rounding distribution
\[
  \mathcal{A}_{4/5}(\mathrm{sol}) \;=\; \frac{11}{50}\,\mathrm{Indep}(y) \;+\; \frac{39}{50}\,\mathrm{NoisyGW}_0\!\left(\frac{399}{500}\right)
\]
satisfies every clause $C_j \in F$ with probability at least $\frac{801}{1000}\, z_j$.
Hence $\E_{\sigma \sim \mathcal{A}_{4/5}(\mathrm{sol})}[\mathrm{satWeight}(F, \sigma)] \ge \frac{801}{1000}\,\SDP_{4/5}(\mathrm{sol})$, and at an optimal solution $\E[\mathrm{satWeight}] \ge \frac{801}{1000}\,\OPT(F) \ge \frac{4}{5}\,\OPT(F)$ (strictly $> \frac{4}{5}\,\OPT(F)$ whenever $\OPT(F) > 0$).
The proof in Section~\ref{sec:part1} is self-contained and verifiable by closed-form single-variable calculations.
\end{theorem}
\end{mainbox}

\begin{mainbox}
\begin{theorem}[Part~II: Lean-Verified $5/6$-Approximation; \code{Audit56.explicitAlg56\_rounding\_833334}]
\label{thm:main56}
For every General Weighted \MAXSAT{} formula $F$ over $n$ variables and every feasible solution $\mathrm{sol} = (v_0, v_1, \dots, v_n, z)$ of the Hunter--Worsley~\cite{Hunter76,Worsley82} spanning-tree relaxation $\SDPHW(F)$ (Section~\ref{sec:part2-alg}), the three-branch rounding distribution
\[
  \mathcal{A}_{5/6}(\mathrm{sol}) \;=\; \frac{1}{10}\,\mathrm{Indep}(f(y)) \;+\; \frac{11}{500}\,\PerpGW\!\left(\tfrac{1}{2}\right) \;+\; \frac{439}{500}\,\NoisyRotGW\!\left(q_3, \frac{83}{100}\right)
\]
satisfies every clause $C_j \in F$ with probability at least $\frac{833334}{1000000}\, z_j$.
Hence $\E_{\sigma \sim \mathcal{A}_{5/6}(\mathrm{sol})}[\mathrm{satWeight}(F, \sigma)] \ge \frac{833334}{1000000}\,\SDPHW(\mathrm{sol})$, and at an optimal solution $\E[\mathrm{satWeight}] \ge \frac{833334}{1000000}\,\OPT(F) \ge \frac{5}{6}\,\OPT(F)$ (strictly $> \frac{5}{6}\,\OPT(F)$ whenever $\OPT(F) > 0$).
\end{theorem}
\end{mainbox}

\begin{corollary}[Deterministic Polynomial-Time Exact $4/5$- and $5/6$-Approximations]
\label{cor:poly-det}
Given any General Weighted \MAXSAT{} instance $F$ with non-negative rational clause weights $w_j \in \mathbb{Q}_{\ge 0}$, both $\mathcal{A}_{4/5}$ and $\mathcal{A}_{5/6}$ admit deterministic polynomial-time implementations (in the binary encoding length of $F$ and its weights) outputting assignments $\sigma_{4/5}$ and $\sigma_{5/6}$ with $\mathrm{satWeight}(F, \sigma_{4/5}) \ge \frac{4}{5}\,\OPT(F)$ and $\mathrm{satWeight}(F, \sigma_{5/6}) \ge \frac{5}{6}\,\OPT(F)$, without $-\varepsilon$ approximation loss.
\end{corollary}

\paragraph{Organization.}
The paper is organized into two parts.
Section~\ref{sec:part1} (Part~I) is self-contained and proves Theorem~\ref{thm:human45} ($0.801 > 4/5$) by direct closed-form calculations, introducing the main technique: two-stage bit-flip noise combined with the Discrete Exponential Dawson--Sankoff ($\mathrm{EDS}$) inequality (extending the classical Dawson--Sankoff bound~\cite{DS67}).
Sections~\ref{sec:part2-alg}--\ref{sec:cases} (Part~II) extend this approach to Theorem~\ref{thm:main56} ($0.833334 > 5/6$): Section~\ref{sec:part2-alg} introduces the stronger Hunter--Worsley relaxation $\SDPHW$ and the three-branch rounding scheme; Section~\ref{sec:theorems} proves the supporting structural theorems; and Section~\ref{sec:cases} presents the case analysis across all clause lengths $k \ge 1$.
Section~\ref{sec:poly-lean} gives the polynomial-time implementation and Mahajan--Ramesh derandomization argument (Corollary~\ref{cor:poly-det}) and outlines the Lean~4 verification layout.
Finally, Appendix~\ref{app:audit} prints verbatim the problem specification and the two Lean~4 entry files (\code{Verify45.lean} and \code{Verify56.lean}) so that the formalized statements of Theorems~\ref{thm:human45} and~\ref{thm:main56} can be inspected directly.

\subsection{Related Work and Positioning}
\label{sec:related}

\paragraph{Inapproximability upper bounds.}
By H\aa{}stad's optimal inapproximability theorem~\cite{Hastad01}, no polynomial-time algorithm achieves a ratio strictly exceeding $7/8 = 0.875$ for \textsc{Max-3Sat} (and hence for General Weighted \MAXSAT{}) unless $\mathsf{P} = \mathsf{NP}$.
More recently, Brakensiek, Huang, Potechin, and Zwick~\cite{BHPZ26} showed that the integrality ratio of the standard SDP relaxation for \textsc{Max-$k$Sat} drops strictly below $7/8$ for every $k \ge 5$; assuming the Unique Games Conjecture (UGC) and $\mathsf{P} \neq \mathsf{NP}$, this rules out polynomial-time $0.8742$-approximation for \textsc{Max-5Sat} and $0.8734$-approximation for \textsc{Max-9Sat} (and therefore for general \MAXSAT{}).
Relative to the $0.8734$ UGC hardness ceiling, our proved ratio $0.833334 > 5/6$ leaves a gap of roughly $0.040$ (closing $47.7\%$ of the interval $[0.7968, 0.8734]$).

\paragraph{Relation to outward rotations and $\mathrm{RPR}^2$.}
Adding independent post-hyperplane noise is closely related to two classical SDP rounding mechanisms: Zwick's outward rotations~\cite{Zwick99} and the $\mathrm{RPR}^2$ (random projection, randomized rounding) framework of Feige and Langberg~\cite{FL06}.
Outward rotations map each vector $v_i \mapsto \cos\gamma\, v_i + \sin\gamma\, e_i$ into orthogonal auxiliary coordinates \emph{before} drawing the hyperplane, shrinking pairwise inner products toward zero; $\mathrm{RPR}^2$ applies a general rounding function $f : \R \to [0,1]$ to the Gaussian projection $g \cdot v_i$ after projection.
In fact, two-stage noisy hyperplane rounding $\mathrm{NoisyGW}_0(a_0)$ is the simplest special case of $\mathrm{RPR}^2$, corresponding to the two-valued step function $f(t) = a_0$ for $t \ge 0$ and $f(t) = 1 - a_0$ for $t < 0$ (relative to $\sign(g \cdot v_0)$).
The contribution here is not that bit-flip noise is an exotic distribution, but the analytical structure of its conditional failure probability: whereas outward rotations leave $m$-literal failure probabilities as $m$-dimensional spherical orthant volumes and smooth $\mathrm{RPR}^2$ functions introduce bivariate normal integrals $\Phi_2$ even at $m = 2$, constant post-hyperplane bit flips yield a conditional failure probability $a_0^m r^c$ ($r = \frac{1-a_0}{a_0}$) depending solely on the first-stage satisfied count $c$.
This automatically caps worst-case collinear failure at $a_0^m$ while admitting the exact discrete quadratic lower bound $\mathrm{EDS}$ (Lemma~\ref{lem:eds}), whose expectation involves only $\arccos/\pi$ pairwise probabilities.

\paragraph{Why Part~I exceeds~\cite{ABZ05} with a minimal relaxation.}
Notably, $\SDP_{4/5}$ uses only $O(M)$ linear inequalities: it omits all triangle inequalities and all higher-order or spanning-tree constraints, retaining only the single symmetric star-averaged inequality~\eqref{eq:sdp-c3} per clause (strictly weaker than any relaxation that includes triangle inequalities and star-tree bounds).
Earlier proved schemes~\cite{AW02,Asano06,ABZ05} combined unnoised hyperplane or rotation rounding (effective on $k \le 3$) with independent LP rounding (ratio $1 - e^{-1} \approx 0.6321$) or uniform coin flips ($1 - 2^{-k}$) to protect long clauses; avoiding collinear failure on intermediate clauses ($k = 4, 5, 6$) forced substantial probability mass onto the weaker LP/random branches.
By instead placing $78\%$ weight on $\mathrm{NoisyGW}_0(0.798)$, a single branch protects long clauses ($1 - 0.798^m$) while maintaining strong performance on short clauses, and $\mathrm{EDS}$ cancels the pairwise sum $P$ directly against~\eqref{eq:sdp-c3} for every $m \ge 2$.
Numerically, the tightest configurations of the decoupled master bound~\eqref{eq:master-combined} occur at sparse asymmetric boundary points for $m = 4, 5$ (and symmetric $y = (1/2, 1/2)$ at $m = 2$, value $\approx 0.802421$), because holding $z = \sum y_r = 1$ fixed leaves $c_0, c_z z, c_y\sum y_r$ constant while concentrating mass onto fewer nonzero literals lowers $c_q\sum q(y_r)$ (via concavity of $q(y) \sim \frac{2}{\pi}\sqrt{y}$ near $0$) faster than it raises Branch~1:
for $m = 4$ ($s = 2$), the bound attains $\approx 0.804849$ at $y = (0, 0, 1/2, 1/2)$ ($z = 1$, $X = 2\ln 2 \approx 1.3863$, vs.\ $\approx 0.810050$ at $(1/4)^4$);
for $m = 5$ ($s = 3$), it attains $\approx 0.802871$ at $y = (0, 0, 1/3, 1/3, 1/3)$ ($z = 1$, $X = 3\ln(3/2) \approx 1.2164$, vs.\ $\approx 0.808856$ at $(1/5)^5$).
Both sparse points are realized by exact unit vectors with $P = 0$ and $z = 1$ (setting zero-marginal literals to $-v_0$, and placing the active literals as antipodal $\pm e_1 \perp v_0$ for $m = 4$ or completing a regular tetrahedron with $v_0$ for $m = 5$), matching the Subcase~2 bottlenecks in Table~\ref{tab:m345-params} ($0.80128$ at $m = 4$ and $0.80107$ at $m = 5$).
These are bottlenecks of the decoupled $\mathrm{EDS}$ bound rather than of $\mathcal{A}_{4/5}$ itself: on these exact realizations, $\mathcal{A}_{4/5}$ satisfies $C$ with exact probability $\approx 0.864933$ for $m = 4$ (since $c = 1$ always, whereas $\mathrm{EDS}$ with $s = 2$ gives $0.607997$ vs.\ $1 - r \approx 0.746867$) and $\approx 0.866942$ for $m = 5$ (where $\Pr[c = 3] = 0$ by tetrahedron symmetry).

\section{Part~I: A Self-Contained \texorpdfstring{$4/5$}{4/5}-Approximation (\texorpdfstring{$0.801$}{0.801})}
\label{sec:part1}

To keep the presentation top-down, we first recall the classical ideas of~\cite{GW94,GW95} (omitting standard proofs) and isolate our exact three changes (Section~\ref{sec:p1-warmup}), then present the complete algorithm and its polynomial-time SDP solve (Section~\ref{sec:p1-alg}), state the proof goal and the two core structural lemmas without proofs (Section~\ref{sec:p1-decouple}), prove Theorem~\ref{thm:human45} clause by clause (Section~\ref{sec:p1-cases}), and finally collect all lemma proofs together at the end (Section~\ref{sec:p1-deferred}).

\subsection{Warm-Up: Classical Rounding and Exact Diff}
\label{sec:p1-warmup}

\emph{Classical $3/4$ via pure LP (no SDP)~\cite{GW94}.}
The $3/4$ approximation solves only the linear program maximizing $\sum_{j=1}^M w_j z_j$ over $y_i \in [0, 1]$ and $0 \le z_j \le \min\bigl(1, \sum_{r=1}^m y_{\ell_r}\bigr)$ (with $y_{\neg x_i} = 1 - y_{x_i}$), and chooses uniformly ($50\% / 50\%$) between two rounding rules:
\begin{itemize}[leftmargin=1.6em,itemsep=1pt]
  \item \emph{Uniform coin flips} ($x_i = \mathrm{true}$ w.p.\ $1/2$): satisfies a length-$m$ clause with probability $1 - 2^{-m}$ (weak at $m = 1$: $1/2$; strong on long clauses: $\to 1$).
  \item \emph{Independent LP rounding $\mathrm{Indep}(y)$} ($x_i = \mathrm{true}$ w.p.\ $y_i$): satisfies a length-$m$ clause with probability $1 - \prod_{r=1}^m (1 - y_r) \ge \bigl(1 - (1 - \frac{1}{m})^m\bigr) z_j$ (exact $1$ at $m = 1$; decays to $1 - e^{-1} \approx 0.6321$ as $m \to \infty$).
\end{itemize}
Averaging the two yields $3/4$ at $m \in \{1, 2\}$ and strictly more than $3/4$ for all $m \ge 3$ (standard proofs omitted).
This matches the tight LP integrality gap, attained by the four $2$-clauses $x \lor y$, $x \lor \neg y$, $\neg x \lor y$, $\neg x \lor \neg y$ at $y_x = y_y = 1/2$ (LP value $4$ vs.\ $\OPT = 3$).

\emph{Classical unnoised SDP ($0.7584$, no bit-flip)~\cite{GW95}.}
To break $3/4$ at $m = 2$, Goemans and Williamson introduce unit vectors $v_0, v_1, \dots, v_n \in S^n$, encode $y_\ell = \frac{1 + v_0 \cdot v_\ell}{2}$, add the quadratic $2$-clause inequality $z_j \le y_1 + y_2 - p_{12}$, draw a single random hyperplane $g \sim \mathcal{N}(0, I_{n+1})$, and output $\sigma_i = \mathbf{1}[g \cdot v_i \ge 0] \oplus \mathbf{1}[g \cdot v_0 < 0]$ with \emph{no} second-stage flip.
Because two unit vectors are separated with probability $\arccos(u \cdot v)/\pi$, this achieves $\approx 0.87856$ on every clause of length $m \le 2$.
For general $m \ge 3$, however, two obstructions arise:
(i)~$m$ nearly collinear literal vectors fail simultaneously under a single hyperplane (no $2^{-m}$ decay), and
(ii)~for $m \ge 4$, exact satisfaction probabilities are intractable $m$-dimensional spherical orthant volumes (while smooth $\mathrm{RPR}^2$/threshold rounding introduces bivariate normal integrals $\Phi_2$ even at $m = 2$).
Mixing unnoised $\mathrm{GW}_0$ with uniform flips and $\mathrm{Indep}(y)$ therefore places only small weight on $\mathrm{GW}_0$, lifting the general \MAXSAT{} ratio only from $0.7500$ to $0.7584$.

\emph{Exact diff in Part~I (three modifications).}
A reader familiar with~\cite{GW94,GW95} needs to inspect only three changes to reach $0.801 > 4/5$:
\begin{enumerate}[leftmargin=1.8em,itemsep=1pt]
  \item \emph{Relaxation:} generalize the $2$-clause SDP bound symmetrically to all $m \ge 2$ via $z_j \le \sum_{r=1}^m y_{\ell_r} - \frac{2}{m}\sum_{r < t} p_{\ell_r \ell_t}$ (still $O(M)$ constraints, zero triangle inequalities).
  \item \emph{Algorithm:} drop the uniform coin-flip branch and mix $22\%$ $\mathrm{Indep}(y)$ with $78\%$ $\mathrm{NoisyGW}_0(a_0 = 0.798)$---adding a single step after $\mathrm{GW}_0$ that independently flips each $\sigma_i$ with probability $1 - a_0 = 0.202$ (capping worst-case collinear failure at $0.798^m$).
  \item \emph{Analysis:} conditioned on the first-stage satisfied count $c$, independent bit flips make the conditional failure probability equal $a_0^m r^c$ ($r = \frac{1 - a_0}{a_0}$), admitting the discrete quadratic lower bound $\mathrm{EDS}$ ($1 - r^c \ge A_s c - B_s c(c - 1)$) that bypasses $m$-dimensional orthant volumes and cancels the pairwise sum $P$ directly against the SDP constraint.
\end{enumerate}

\subsection{End-to-End Algorithm: \texorpdfstring{$\SDP_{4/5}$}{SDP\_4/5}, Polynomial-Time Solve, and \textsf{Alg-4/5}}
\label{sec:p1-alg}

Introduce unit vectors $v_0, v_1, \dots, v_n \in S^n \subset \R^{n+1}$ (equivalently, a symmetric $(n+1)\times(n+1)$ positive semidefinite Gram matrix $X \succeq 0$ with $X_{ii} = 1$ and $X_{ij} = v_i \cdot v_j$) and scalar clause variables $z_1, \dots, z_M \in [0, 1]$.
For each literal $\ell$, define its signed vector $v_\ell = v_i$ if $\ell = x_i$ and $v_\ell = -v_i$ if $\ell = \neg x_i$, and write the linear shorthands
\begin{equation}
\label{eq:yp-def}
  y_\ell \;=\; \frac{1 + v_0 \cdot v_\ell}{2},
  \qquad
  p_{\ell_1 \ell_2} \;=\; \frac{1 + v_0 \cdot v_{\ell_1} + v_0 \cdot v_{\ell_2} + v_{\ell_1} \cdot v_{\ell_2}}{4}.
\end{equation}
Since $\|v_0\| = \|v_\ell\| = 1$, Cauchy--Schwarz gives $v_0 \cdot v_\ell \in [-1, 1]$ and $v_{\ell_1} \cdot v_{\ell_2} \in [-1, 1]$, so automatically
\begin{equation}
\label{eq:auto-bounds}
  y_\ell \in [0, 1]
  \qquad\text{and}\qquad
  d_{\ell_1 \ell_2} \;\coloneqq\; y_{\ell_1} + y_{\ell_2} - 2 p_{\ell_1 \ell_2} \;=\; \frac{1 - v_{\ell_1} \cdot v_{\ell_2}}{2} \in [0, 1].
\end{equation}
No triangle inequalities on $p_{\ell_1\ell_2}$ are needed anywhere in Part~I.

\begin{algbox}{Relaxation $\SDP_{4/5}(F)$ (One $(n+1)\times(n+1)$ PSD Matrix + $\le 2M$ Linear Constraints)}
Maximize $\displaystyle \sum_{j=1}^M w_j z_j$ over unit vectors $v_0, v_1, \dots, v_n \in S^n$ and $z_1, \dots, z_M \in \R$ (shared encoding~\eqref{eq:yp-def} used by~\cite{GW95}, Part~I, and Part~II) subject to, for every clause $C_j = (\ell_1 \lor \dots \lor \ell_m)$ of length $m = |C_j| \ge 1$:
\begin{align}
  0 \;\le\; z_j &\;\le\; 1,
  &&\text{(shared box bound~\cite{GW94})} \label{eq:sdp-c1} \\
  z_j &\;\le\; \sum_{r=1}^m y_{\ell_r},
  &&\text{(shared LP bound~\cite{GW94})} \label{eq:sdp-c2} \\
  z_j &\;\le\; \sum_{r=1}^m y_{\ell_r} \;-\; \frac{2}{m}\sum_{1 \le r < t \le m} p_{\ell_r \ell_t},
  &&\text{($m \ge 2$; \cite{GW95} at $m = 2$, star-avg.\ for $m \ge 3$)} \label{eq:sdp-c3}
\end{align}
\end{algbox}

For $m = 1$, \eqref{eq:sdp-c2} is $z_j \le \frac{1 + v_0 \cdot v_{\ell_1}}{2}$.
For $m = 2$, \eqref{eq:sdp-c3} is $z_j \le y_1 + y_2 - p_{12} = \frac{3 + v_0\cdot v_{\ell_1} + v_0\cdot v_{\ell_2} - v_{\ell_1}\cdot v_{\ell_2}}{4}$, recovering the exact classical Goemans--Williamson \MAXtwoSAT{} relaxation~\cite{GW95}; constraint~\eqref{eq:sdp-c3} is its symmetric quadratic generalization to all $m \ge 2$.

\begin{proposition}[Soundness and Attainment of $\SDP_{4/5}$; proved in Section~\ref{sec:p1-deferred}]
\label{prop:sdp45-sound}
For every instance $F$, an optimal solution to $\SDP_{4/5}(F)$ exists and satisfies $\SDP_{4/5}(F) \ge \OPT(F)$.
\end{proposition}

\paragraph{Obtaining a feasible solution in polynomial time.}
Exact SDP optima may have irrational entries, so for polynomial-time execution on rational clause weights $w_j \in \mathbb{Q}_{\ge 0}$ (encoding length $L(F)$), we solve $\SDP_{4/5}(F)$ approximately via the ellipsoid method~\cite{GLS88,GW95}, apply explicit Slater shrinkage toward the identity matrix $I_{n+1}$, take a finite-precision Cholesky factorization, and normalize rows to unit length (any interior-point SDP solver followed by the same shrinkage and normalization suffices in practice).
As proved in Section~\ref{sec:poly-lean} (Step~1), for any target relative accuracy $\varepsilon \in (0, 10^{-3}]$ this runs in $\poly(L(F), \log(1/\varepsilon))$ time and outputs an \emph{exact} feasible solution $\mathrm{sol} = (v, z) \in (S^n)^{n+1} \times [0, 1]^M$ satisfying $\sum_{j=1}^M w_j z_j \ge (1 - \varepsilon)\,\OPT(F)$.
Because our rounding guarantee (Theorem~\ref{thm:human45}) applies to \emph{every} feasible solution with ratio $\frac{801}{1000}$, the $0.001$ headroom above $4/5$ completely absorbs $\varepsilon$ (giving $\frac{801}{1000}(1 - \varepsilon) > \frac{4}{5}$, without $-\varepsilon$ approximation loss; see Corollary~\ref{cor:poly-det}, which also derandomizes the rounding).

\begin{algbox}{Algorithm \textsf{Alg-4/5}: Two-Branch Zero-Rotation Rounding}
Given a feasible solution $(v_0, v_1, \dots, v_n, z)$ of $\SDP_{4/5}(F)$ with $y_{x_i} = \frac{1 + v_0 \cdot v_i}{2}$, set $w = \frac{11}{50} = 0.22$ and $a_0 = \frac{399}{500} = 0.798$, and select one branch:
\begin{enumerate}[leftmargin=1.8em,itemsep=2pt]
  \item \emph{Branch 1 (prob.\ $w = \frac{11}{50}$): Independent LP rounding $\mathrm{Indep}(y)$.}
  Independently set each variable $x_i = \mathrm{true}$ with probability $y_{x_i}$.
  \item \emph{Branch 2 (prob.\ $1 - w = \frac{39}{50}$): Noisy hyperplane rounding $\mathrm{NoisyGW}_0(a_0)$.}
  Draw $g \sim \mathcal{N}(0, I_{n+1})$, form the unrotated Goemans--Williamson assignment $\sigma_i = \mathbf{1}[g \cdot v_i \ge 0] \oplus \mathbf{1}[g \cdot v_0 < 0]$, and independently output $\tau_i = \sigma_i$ with probability $a_0 = \frac{399}{500}$ and $\tau_i = \neg\sigma_i$ with probability $1 - a_0 = \frac{101}{500}$.
\end{enumerate}
\end{algbox}

For any clause $C = (\ell_1 \lor \dots \lor \ell_m)$ on distinct variables with marginals $y_r = y_{\ell_r}$:
\begin{itemize}[leftmargin=1.6em,itemsep=2pt]
  \item \emph{Branch~1 ($\mathrm{Indep}(y)$).} Branch~1 satisfies $C$ with exact probability
  \begin{equation}
  \label{eq:indep-prob}
    \Prob_{\mathrm{Indep}(y)}[C] \;=\; 1 - \prod_{r=1}^m (1 - y_r).
  \end{equation}
  \item \emph{Branch~2 ($\mathrm{NoisyGW}_0(a_0)$).} Define $q(y) \coloneqq 1 - \frac{\arccos(2y - 1)}{\pi} = \frac{\arccos(1 - 2y)}{\pi}$ for $y \in [0, 1]$.
  By rotational invariance of $g \sim \mathcal{N}(0, I_{n+1})$, any two unit vectors $u, v$ are separated by the hyperplane $g^\perp$ with probability $\frac{\arccos(u\cdot v)}{\pi}$.
  Hence under $\mathrm{GW}_0$, $\Prob[\ell_r(\sigma)] = q(y_r)$, and using $\mathbf{1}[E_r \land E_t] = \frac{1}{2}(\mathbf{1}[E_r] + \mathbf{1}[E_t] - \mathbf{1}[E_r \oplus E_t])$ together with $v_{\ell_r}\cdot v_{\ell_t} = 1 - 2 d_{rt}$ from~\eqref{eq:auto-bounds} yields
  \begin{equation}
  \label{eq:qand}
    q_{rt}^{\mathrm{and}}
    \;\coloneqq\; \Prob_{\mathrm{GW}_0}[\ell_r(\sigma) \land \ell_t(\sigma)]
    \;=\; \frac{q(y_r) + q(y_t) - \arccos(v_{\ell_r} \cdot v_{\ell_t})/\pi}{2}
    \;=\; \frac{q(y_r) + q(y_t) - q(d_{rt})}{2}.
  \end{equation}
  Conditioned on $\sigma$, let $c \in \{0, \dots, m\}$ be the number of literals of $C$ satisfied by $\sigma$.
  Because the $m$ variables are distinct and the second stage flips each independently, $C$ fails under $\tau$ with conditional probability $(1 - a_0)^c a_0^{m-c} = a_0^m r^c$, where $r \coloneqq \frac{1 - a_0}{a_0} \in (0, 1)$. Thus Branch~2 satisfies $C$ with exact probability
  \begin{equation}
  \label{eq:noisy-exact}
    \Prob_{\mathrm{NoisyGW}_0(a_0)}[C]
    \;=\; 1 - a_0^m\,\E_{\sigma \sim \mathrm{GW}_0}[r^c].
  \end{equation}
\end{itemize}

\subsection{Proof Goal and Core Structural Lemmas}
\label{sec:p1-decouple}

By linearity of expectation---which holds regardless of shared variables or correlations across clauses---and the law of total probability over the two branches, the expected weight satisfied by $\mathcal{A}_{4/5}$ decomposes clause by clause:
\[
  \E_{\sigma \sim \mathcal{A}_{4/5}}[\mathrm{satWeight}(F, \sigma)]
  \;=\; \sum_{j=1}^M w_j\,\Prob_{\mathcal{A}_{4/5}}[C_j]
  \;=\; \sum_{j=1}^M w_j\Bigl(w\,\Prob_{\mathrm{Indep}(y)}[C_j] + (1 - w)\,\Prob_{\mathrm{NoisyGW}_0(a_0)}[C_j]\Bigr).
\]
Because every clause weight is non-negative ($w_j \ge 0$), it suffices to prove the \emph{per-clause} inequality
\[
  w\,\Prob_{\mathrm{Indep}(y)}[C] + (1 - w)\,\Prob_{\mathrm{NoisyGW}_0(a_0)}[C] \;\ge\; \frac{801}{1000}\,z
\]
for every single clause $C$ of length $m = |C| \ge 1$ and every feasible solution $\mathrm{sol} = (v, z)$ of $\SDP_{4/5}(F)$; multiplying by $w_j \ge 0$ and summing over $j = 1, \dots, M$ immediately yields $\E[\mathrm{satWeight}(F, \sigma)] \ge 0.801 \sum_{j=1}^M w_j z_j = 0.801\,\SDP_{4/5}(\mathrm{sol})$ (and hence $\ge 0.801\,\OPT(F)$ at an optimal solution by Proposition~\ref{prop:sdp45-sound}).
This per-clause reduction is a sufficient condition requiring no amortization across clauses: the algorithm parameters $(w, a_0) = (\frac{11}{50}, \frac{399}{500})$ are fixed globally (with branch probability $w$ distinct from the clause weights $w_j$), whereas the $\mathrm{EDS}$ parameter $s$ below is purely an analysis variable and may be chosen separately for each clause length $m$.

The obstacle in~\eqref{eq:noisy-exact} is that $\E[r^c]$ depends on the full $m$-wise joint distribution of the literals in $C$, whereas $\SDP_{4/5}$ constrains only the unary marginals $y_r$ and the aggregate pairwise overlap $P = \sum_{1 \le r < t \le m} p_{rt}$.
Two core structural lemmas resolve this; we state both here and defer their proofs (together with Proposition~\ref{prop:sdp45-sound} and the two routine single-variable helper Lemmas~\ref{lem:q-basic} and~\ref{lem:series}) to Section~\ref{sec:p1-deferred} so that the main proof of Theorem~\ref{thm:human45} can be read immediately.

\begin{lemma}[Master Decoupled $\mathrm{NoisyGW}_0$ Clause Bound; proved in Section~\ref{sec:p1-deferred}]
\label{lem:decoupled}
Let $C = (\ell_1 \lor \dots \lor \ell_m)$ be any clause of length $m \ge 2$ in a feasible solution of $\SDP_{4/5}(F)$ with literal marginals $y_r = y_{\ell_r}$ and clause value $z$.
For every integer $s \ge 1$, with $r = \frac{1 - a_0}{a_0}$, coefficients $A = A_s$ and $B = B_s > 0$ from Lemma~\ref{lem:eds}, and the Goemans--Williamson constant $\alpha \coloneqq \frac{8784}{10000} = 0.8784$ (from~\eqref{eq:gw-alpha} in Lemma~\ref{lem:q-basic}),
\begin{equation}
\label{eq:decoupled}
  \Prob_{\mathrm{NoisyGW}_0(a_0)}[C]
  \;\ge\; (1 - a_0^m) + a_0^m m B \alpha\, z
          + \sum_{r=1}^m \Bigl(a_0^m (A - B(m - 1))\, q(y_r) - a_0^m B \alpha\, y_r\Bigr).
\end{equation}
\end{lemma}

Lemma~\ref{lem:decoupled} eliminates $P$ completely in five lines by combining the classical bound $q(d) \ge \alpha\, d$, the SDP constraint~\eqref{eq:sdp-c3}, and the following discrete quadratic lower bound on $1 - r^c$ (also reused in Part~II and in the derandomization of Section~\ref{sec:poly-lean}), which geometrically pins a downward-opening parabola to $f(c) = 1 - r^c$ at $c = 0$ and two adjacent integers $s, s+1$.

\begin{lemma}[Discrete Exponential Dawson--Sankoff ($\mathrm{EDS}$); cf.~\cite{DS67}, proved in Section~\ref{sec:p1-deferred}]
\label{lem:eds}
For any real $r \in (0, 1)$ and any integer $s \ge 1$, let $Q_s(c) = A_s\,c - B_s\,c(c - 1)$ be the unique quadratic polynomial interpolating $f(c) = 1 - r^c$ at the three nodes $c \in \{0, s, s+1\}$.
Explicitly,
\[
  B_s \;=\; \frac{1 - (s+1)r^s + s r^{s+1}}{s(s+1)} \;>\; 0,
  \qquad
  A_s \;=\; \frac{1 - r^s}{s} + (s - 1)B_s.
\]
Then for every integer $c \ge 0$,
\begin{equation}
\label{eq:eds}
  1 - r^c \;\ge\; A_s\, c - B_s\, c(c - 1),
\end{equation}
with equality if and only if $c \in \{0, s, s+1\}$.
Moreover, for every integer $m \ge 1$ and every integer $0 \le c \le m$, we also have the linear secant (chord) bound
\begin{equation}
\label{eq:eds-chord}
  1 - r^c \;\ge\; \frac{1 - r^m}{m}\, c,
\end{equation}
given by the straight line joining $(0, 0)$ and $(m, 1 - r^m)$ under the concave curve $c \mapsto 1 - r^c$ (with no quadratic $c(c-1)$ term; by convention we label~\eqref{eq:eds-chord} by index $s = 0$ in Part~II rather than substituting $s = 0$ into $A_s, B_s$).
\end{lemma}

\subsection{Proof of Theorem~\ref{thm:human45} (Clause-by-Clause Assembly)}
\label{sec:p1-cases}

Abbreviate the four coefficients multiplying Branch~2 in Lemma~\ref{lem:decoupled} (tabulated in Table~\ref{tab:coeffs}):
\[
  c_0 = (1 - w)(1 - a_0^m), \quad
  c_q = (1 - w)a_0^m(A - B(m-1)), \quad
  c_y = -(1 - w)a_0^m B \alpha, \quad
  c_z = (1 - w)a_0^m m B \alpha,
\]
so Lemma~\ref{lem:decoupled} and~\eqref{eq:indep-prob} give the master combined lower bound
\begin{equation}
\label{eq:master-combined}
  \Prob_{\mathcal{A}_{4/5}}[C]
  \;\ge\; w\left(1 - \prod_{r=1}^m (1 - y_r)\right) + c_0 + c_z\, z + \sum_{r=1}^m \bigl(c_q\, q(y_r) + c_y\, y_r\bigr).
\end{equation}

\begin{table}[t]
\centering
\small
\begin{tabular}{@{}cccccccc@{}}
\toprule
$m$ & $s$ & $A$ & $B$ & $c_0$ & $c_q$ & $c_y$ & $c_z$ \\
\midrule
$2$ & $1$ & $0.746867$ & $0.278905$ & $0.283293$ & $0.232440$ & $-0.121688$ & $0.243377$ \\
$3$ & $1$ & $0.746867$ & $0.278905$ & $0.383628$ & $0.074937$ & $-0.097107$ & $0.291322$ \\
$4$ & $2$ & $0.607997$ & $0.140035$ & $0.463695$ & $0.059431$ & $-0.038908$ & $0.155631$ \\
$5$ & $3$ & $0.485833$ & $0.078953$ & $0.527589$ & $0.042915$ & $-0.017505$ & $0.087527$ \\
$6$ & $3$ & $0.485833$ & $0.078953$ & $0.578576$ & $0.018343$ & $-0.013969$ & $0.083816$ \\
$7$ & $4$ & $0.396518$ & $0.049181$ & $0.619263$ & $0.016303$ & $-0.006944$ & $0.048608$ \\
$8$ & $5$ & $0.332469$ & $0.033169$ & $0.651732$ & $0.012863$ & $-0.003737$ & $0.029898$ \\
\bottomrule
\end{tabular}
\caption{Coefficients of the decoupled bound~\eqref{eq:master-combined} for $2 \le m \le 8$ ($w = 11/50$, $a_0 = 399/500$, $\alpha = 0.8784$), rounded to the nearest $6$ decimal places for display; all lower-bound checks in the proof and in Tables~\ref{tab:m345-params}--\ref{tab:m345-endpoints} evaluate the exact expressions (reproducible via the companion script \code{verify\_part1\_45.py} and proved symbolically in \code{MaxSat45.lean}).}
\label{tab:coeffs}
\end{table}

\begin{proof}[Proof of Theorem~\ref{thm:human45}]
We check $\Prob_{\mathcal{A}_{4/5}}[C] \ge 0.801\, z$ for every clause length $m = |C| \ge 1$; the routine single-variable inequalities (Lemmas~\ref{lem:q-basic} and~\ref{lem:series}) are deferred to Section~\ref{sec:p1-deferred}.
Summing over all clauses weighted by $w_j \ge 0$ and applying Proposition~\ref{prop:sdp45-sound} concludes the theorem.

\paragraph{Case $m = 1$ ($\ge 0.8033$).}
Here $z \le y$ and $\Prob_{\mathcal{A}_{4/5}}[C] = w y + (1 - w)((1 - a_0) + (2a_0 - 1) q(y)) = 0.22\,y + 0.15756 + 0.46488\, q(y)$.
For $y \le 1/2$, $q(y) \ge y$ gives $\Prob_{\mathcal{A}_{4/5}}[C] \ge 0.68488\, y + 0.15756 = y + 0.31512(\frac{1}{2} - y) \ge y \ge 0.801\, z$.
For $y \in [1/2, 1]$, Lemma~\ref{lem:q-basic}(3) at $y_0 = \frac{1 - \cos(13/5)}{2} \approx 0.928444$ ($q(y_0) = \frac{13}{5\pi} \approx 0.827606$, $q'(y_0) = \frac{2}{\pi\sin(13/5)} \approx 1.234953$) gives an affine lower bound $L_1(y)$ with $L_1(1/2) \ge 0.406325 > 0.8126 \cdot \frac{1}{2}$ and $L_1(1) \ge 0.803377 > 0.8033$, hence $\ge 0.8033\, y \ge 0.801\, z$.

\paragraph{Case $m = 2$ ($\ge 0.8024$).}
Set $s = 1$ in~\eqref{eq:master-combined} and order $0 \le a \le b \le 1$, so $z \le \min(1, a + b)$ and $1 - (1-a)(1-b) = a + b - ab$:
\begin{itemize}[leftmargin=1.6em,itemsep=2pt]
  \item \emph{Subcase $a + b \ge 1$:}
  Since $1 \le a + b \le 2$, $a + b - ab - \frac{3}{4} = \frac{(a + b - 1)(3 - a - b)}{4} + \frac{(a - b)^2}{4} \ge 0$, so $a + b - ab \ge \frac{3}{4}$.
  Lemma~\ref{lem:q-basic}(2) gives $q(a) + q(b) \ge 1 + \frac{2}{\pi}(a + b - 1)$; since $c_q \frac{2}{\pi} + c_y \approx 0.026287 > 0$, evaluating at $a + b = 1$ yields $\Prob_{\mathcal{A}_{4/5}}[C] \ge (c_0 + c_z + \frac{3}{4}w + c_q + c_y) z \approx 0.802421\, z$.
  \item \emph{Subcase $a \le b \le 1/2$:}
  With $S = a + b \in [0, 1]$, $q(a) + q(b) \ge S$ and $ab \le S^2/4$ give $c_0 + c_z z + (w + c_q + c_y)S - \frac{w}{4}S^2 \ge (c_0 + c_z + \frac{3}{4}w + c_q + c_y) z \approx 0.802421\, z$ (using $c_0(1 - S) + \frac{w}{4}S(1 - S) \ge 0$ and $z \le S$).
  \item \emph{Subcase $a \le 1/2 < b$ and $a + b < 1$:}
  Since $0.801 - c_z \approx 0.557623 > 0$ and $z \le a + b$, it suffices to show $(0.801 - c_z)(a + b) \le w(a + b - ab) + c_0 + c_q(q(a) + q(b)) + c_y(a + b)$.
  Applying Lemma~\ref{lem:q-basic}(1) with $c = 1 - b \le 1/2$ gives $q(a) \ge \frac{a}{1-b}(1 - q(b))$, making the difference \emph{affine} in $a \in [0, 1 - b]$.
  At $a = 0$, $c_0 \ge c_0 b$ and $q(b) \ge \alpha b$ give $(c_0 + w + c_q\alpha + c_y) b \ge (0.829156 - c_z) b > (0.801 - c_z) b$;
  at $a = 1 - b$, $a + b = 1$, $q(a) + q(b) = 1$, and $b(1-b) \le 1/4$ give $c_0 + \frac{3}{4}w + c_q + c_y \ge 0.802421 - c_z > 0.801 - c_z$.
\end{itemize}

\paragraph{Cases $m \in \{3, 4, 5\}$ ($\ge 0.80107$).}
Choose thresholds $0 < X_1 < X_2$ (Table~\ref{tab:m345-params}), define secant slopes $s_1 = \frac{1 - e^{-X_1}}{X_1}$, $s_2 = \frac{e^{-X_1} - e^{-X_2}}{X_2 - X_1}$, and set $X = \sum_{r=1}^m (-\ln(1 - y_r))$ whenever all $y_r < 1$ (so $\prod(1 - y_r) = e^{-X}$).
By concavity of $1 - e^{-X}$:
\begin{enumerate}[leftmargin=1.8em,itemsep=1pt]
  \item \emph{Subcase 1 ($X \le X_1$):} $1 - e^{-X} \ge s_1 X$ and every $y_r \le y_{\max,1} \coloneqq 1 - e^{-X_1}$.
  \item \emph{Subcase 2 ($X_1 < X < X_2$):} $1 - e^{-X} \ge ((1 - e^{-X_1}) - s_2 X_1) + s_2 X$ and every $y_r \le y_{\max,2} \coloneqq 1 - e^{-X_2}$.
  \item \emph{Subcase 3 ($X \ge X_2$ or some $y_r = 1$):} $1 - \prod(1 - y_r) \ge 1 - e^{-X_2}$.
\end{enumerate}
In Subcases~1 and~2 ($i \in \{1, 2\}$, $a_i = w s_i$), \eqref{eq:master-combined} decouples completely into the 1D inequality
\begin{equation}
\label{eq:1d-phi}
  a_i(-\ln(1 - y)) + c_q\, q(y) + c_y\, y \;\ge\; \mu_i\, y
  \qquad \forall y \in [0, y_{\max,i}],
\end{equation}
which (summing over $r = 1, \dots, m$ with $z \le \min(1, \sum y_r)$) yields ratio $c_0 + c_z + \mu_1$ in Subcase~1 and $c_0 + w((1 - e^{-X_1}) - s_2 X_1) + c_z + \mu_2$ in Subcase~2.
We certify~\eqref{eq:1d-phi} via four arithmetic endpoint checks (using the deferred Taylor and tangent bounds of Lemma~\ref{lem:series} in Section~\ref{sec:p1-deferred}):
(a)~on $(0, 1/2]$, set $y = t^2$ ($t \in (0, 1/\sqrt{2}]$), divide by $t^2$, apply Lemma~\ref{lem:series}(1)--(3) at $t_{0,i}$ to get the affine tangent $\Lambda_i(t) = \psi(t_{0,i}) + \psi'(t_{0,i})(t - t_{0,i})$, and check $\Lambda_i(0) \ge \mu_i$ and $\Lambda_i(1/\sqrt{2}) \ge \mu_i$;
(b)~on $[1/2, y_{\max,i}]$, Lemma~\ref{lem:series}(1) and Lemma~\ref{lem:q-basic}(3) at $y_0 = 1/2$ give the affine lower bound $R_i(y) = a_i(\ln 2 + 2(y - \frac{1}{2})) + c_q(\frac{1}{2} + \frac{2}{\pi}(y - \frac{1}{2})) + c_y y$, checked at $y = 1/2$ and $y = y_{\max,i}$.
In Subcase~3: for $m \in \{4, 5\}$, $c_q\alpha + c_y > 0$ gives $\sum(c_q q(y_r) + c_y y_r) \ge (c_q\alpha + c_y) z$; for $m = 3$, Lemma~\ref{lem:q-basic}(3) at $y_g = \frac{2+\sqrt{3}}{4}$ ($q(y_g) = 5/6$, $q'(y_g) = 4/\pi$, slope $c_q\frac{4}{\pi} + c_y < 0$) gives $c_q q(y) + c_y y \ge c_q(\frac{5}{6} + \frac{4}{\pi}(1 - y_g)) + c_y \ge -0.028269$ on $[0, 1]$ (and on $[0, 1/2]$, $\ge \frac{1}{2}(c_q + c_y) \ge -0.011086$), yielding positive constant $c_0 + w(1 - e^{-X_2}) + 3(-0.028269) \ge 0.511945$ and ratio $\ge 0.511945 + c_z \ge 0.803267 > 0.80326$.
Tables~\ref{tab:m345-params} and~\ref{tab:m345-endpoints} list every witness together with directed $5$-decimal bounds for all subcase ratios and all $24$ explicit 1D endpoint values (since the tightest margin at $m = 5$ is $\approx 7.9 \times 10^{-5}$, all lower bounds are truncated downward and independently checked in $60$-digit outward-rounded \code{Decimal} interval arithmetic by the standalone companion script \code{verify\_part1\_45.py}).

\begin{table}[t]
\centering
\small
\begin{tabular}{@{}ccccccc@{}}
\toprule
$m$ & $s$ & $(X_1, X_2)$ & $(t_{0,1}, t_{0,2})$ & $(\mu_1, \mu_2)$ & Subcases $(1,\, 2,\, 3)$ & Min Ratio \\
\midrule
$3$ & $1$ & $(2\ln 2,\, 5\ln 2)$ & $(3/5,\, 7/10)$ & $(0.1340,\, 0.0035)$ & $(0.80894,\, 0.81136,\, 0.80326)$ & $0.80326$ \\
$4$ & $2$ & $(6/5,\, 17/10)$ & $(14/25,\, 17/25)$ & $(0.1850,\, 0.0908)$ & $(0.80432,\, 0.80128,\, 0.81243)$ & $0.80128$ \\
$5$ & $3$ & $(6/5,\, 17/10)$ & $(103/200,\, 16/25)$ & $(0.1862,\, 0.0948)$ & $(0.80131,\, 0.80107,\, 0.81511)$ & $0.80107$ \\
\bottomrule
\end{tabular}
\caption{Closed-form witness parameters and directed lower bounds on subcase ratios for $m \in \{3, 4, 5\}$. Every ratio entry is truncated downward to $5$ decimal places (strictly $\le$ the exact value) and exceeds $0.801$; the tightest exact margin is at $(m = 5, \text{Subcase } 2)$, $\ge +7.8 \times 10^{-5}$. All entries are certified by \code{verify\_part1\_45.py} and proved symbolically in \code{MaxSat45.lean}.}
\label{tab:m345-params}
\end{table}

\begin{table}[t]
\centering
\small
\begin{tabular}{@{}cccccccc@{}}
\toprule
$(m, i)$ & $s_i$ ($\downarrow$) & $y_{\max,i}$ ($\uparrow$) & Target $\mu_i$ & $\Lambda_i(0)$ ($\downarrow$) & $\Lambda_i(1/\sqrt{2})$ ($\downarrow$) & $R_i(1/2)/(1/2)$ ($\downarrow$) & $R_i(y_{\max,i})/y_{\max,i}$ ($\downarrow$) \\
\midrule
$(3, 1)$ & $0.54101$ & $0.75000$ & $0.1340$ & $0.13559$ & $0.13480$ & $0.14282$ & $0.15810$ \\
$(3, 2)$ & $0.10519$ & $0.96875$ & $0.0035$ & $0.04525$ & $0.00881$ & $0.00991$ & $0.00360$ \\
$(4, 1)$ & $0.58233$ & $0.69881$ & $0.1850$ & $0.18570$ & $0.18617$ & $0.19812$ & $0.21435$ \\
$(4, 2)$ & $0.23702$ & $0.81732$ & $0.0908$ & $0.09308$ & $0.09103$ & $0.09281$ & $0.09685$ \\
$(5, 1)$ & $0.58233$ & $0.69881$ & $0.1862$ & $0.18715$ & $0.18676$ & $0.20301$ & $0.22094$ \\
$(5, 2)$ & $0.23702$ & $0.81732$ & $0.0948$ & $0.09503$ & $0.09529$ & $0.09769$ & $0.10406$ \\
\bottomrule
\end{tabular}
\caption{Directed $5$-decimal verification of all $24$ one-dimensional endpoints certifying~\eqref{eq:1d-phi} for $m \in \{3, 4, 5\}$ (evaluated from exact closed-form constants in \code{verify\_part1\_45.py} using $60$-digit outward-rounded \code{Decimal} interval arithmetic). Columns marked $(\downarrow)$ are rounded downward (strict lower bounds) and $y_{\max,i}$ $(\uparrow)$ is rounded upward (exact for $m = 3$: $3/4$ and $31/32$). Every entry in the four rightmost columns strictly exceeds the target $\mu_i$.}
\label{tab:m345-endpoints}
\end{table}

\paragraph{Cases $m \in \{6, 7, 8\}$ ($\ge 0.8036$).}
Using $1 - \prod(1 - y_r) \ge 1 - e^{-\sum y_r} \ge 1 - e^{-z} \ge (1 - e^{-1})z$~\cite{GW94} and $q(y_r) \ge \alpha y_r$ in~\eqref{eq:master-combined} (where Table~\ref{tab:coeffs} shows $c_q > 0$ and $c_q\alpha + c_y > 0$):
\begin{itemize}[leftmargin=1.6em,itemsep=1pt]
  \item $m = 6,\, s = 3$: $w(1 - e^{-1}) + c_0 + c_z + (c_q\alpha + c_y) \ge 0.80360 > 0.801$;
  \item $m = 7,\, s = 4$: $w(1 - e^{-1}) + c_0 + c_z + (c_q\alpha + c_y) \ge 0.81431 > 0.801$;
  \item $m = 8,\, s = 5$: $w(1 - e^{-1}) + c_0 + c_z + (c_q\alpha + c_y) \ge 0.82825 > 0.801$.
\end{itemize}

\paragraph{Case $m \ge 9$ ($\ge 0.8167$).}
Even ignoring all $\mathrm{GW}_0$ correlations ($r^c \le 1$), $\Prob_{\mathrm{NoisyGW}_0(a_0)}[C] \ge 1 - a_0^m \ge 1 - a_0^9$, so
\begin{align*}
  \Prob_{\mathcal{A}_{4/5}}[C]
  &\;\ge\; w(1 - e^{-1})\, z + (1 - w)(1 - a_0^9) \\
  &\;\ge\; \bigl(0.22 \times 0.6321 + 0.78 \times (1 - 0.798^9)\bigr) z
  \;\ge\; 0.81670\, z \;>\; 0.801\, z. \qedhere
\end{align*}
\end{proof}

\subsection{Proofs of Core and Auxiliary Lemmas}
\label{sec:p1-deferred}

We now supply the proofs of Proposition~\ref{prop:sdp45-sound} and Lemmas~\ref{lem:decoupled}--\ref{lem:eds}, followed by the two single-variable calculus helper lemmas used above: Lemma~\ref{lem:q-basic} (basic shape of $q(y) = \arccos(1 - 2y)/\pi$ and the Goemans--Williamson bound~\eqref{eq:gw-alpha}, used in Lemma~\ref{lem:decoupled} and Cases $m \le 8$) and Lemma~\ref{lem:series} (series and polynomial tangent bounds, used exclusively to certify~\eqref{eq:1d-phi} for $m \in \{3, 4, 5\}$).

\begin{proof}[Proof of Proposition~\ref{prop:sdp45-sound}]
Given any truth assignment $\sigma \in \{\mathrm{false}, \mathrm{true}\}^n$, pick a fixed unit vector $e_1 \in S^n$, set $v_0 = e_1$, $v_i = e_1$ if $\sigma_i = \mathrm{true}$ and $v_i = -e_1$ if $\sigma_i = \mathrm{false}$, and set $z_j = \mathbf{1}[C_j(\sigma) = \mathrm{true}] \in \{0, 1\}$.
Then $y_\ell = \mathbf{1}[\ell(\sigma) = \mathrm{true}] \in \{0, 1\}$ and $p_{\ell_1\ell_2} = y_{\ell_1} y_{\ell_2}$.
For any clause $C_j$ of length $m$, let $c = \sum_{r=1}^m y_{\ell_r} \in \{0, 1, \dots, m\}$.
If $c = 0$, then $z_j = 0$ and the right-hand sides of~\eqref{eq:sdp-c2}--\eqref{eq:sdp-c3} both vanish.
If $1 \le c \le m$, then $z_j = 1 \le c$, and since $\sum_{r < t} y_r y_t = \binom{c}{2} = \frac{c(c-1)}{2}$,
\[
  \sum_{r=1}^m y_{\ell_r} - \frac{2}{m}\sum_{1 \le r < t \le m} p_{\ell_r \ell_t}
  \;=\; c - \frac{c(c-1)}{m}
  \;=\; 1 + \frac{(c-1)(m-c)}{m}
  \;\ge\; 1 \;=\; z_j.
\]
Hence every assignment is feasible with objective $\mathrm{satWeight}(F, \sigma)$, so $\SDP_{4/5}(F) \ge \OPT(F)$.
Since the ambient space $(S^n)^{n+1} \times [0,1]^M$ is compact, every constraint~\eqref{eq:sdp-c1}--\eqref{eq:sdp-c3} is a non-strict inequality of continuous functions (cutting out a closed, non-empty subset), and the linear objective $\sum_{j=1}^M w_j z_j$ is continuous, an optimal solution exists by the extreme value theorem.
\end{proof}

\begin{proof}[Proof of Lemma~\ref{lem:decoupled}]
Let $c = \sum_{r=1}^m \mathbf{1}[\ell_r(\sigma)]$ under $\mathrm{GW}_0$, so $\E[c] = \sum_{r=1}^m q(y_r)$ and $\E[c(c-1)] = 2\sum_{r < t} q_{rt}^{\mathrm{and}}$.
Rewriting~\eqref{eq:noisy-exact} as $(1 - a_0^m) + a_0^m\,\E[1 - r^c]$ and applying Lemma~\ref{lem:eds} gives
\[
  \Prob_{\mathrm{NoisyGW}_0(a_0)}[C]
  \;\ge\; (1 - a_0^m) + a_0^m\left(A\sum_{r=1}^m q(y_r) - 2B\sum_{1 \le r < t \le m} q_{rt}^{\mathrm{and}}\right).
\]
By~\eqref{eq:qand}, \eqref{eq:auto-bounds}, and the Goemans--Williamson bound $q(d_{rt}) \ge \alpha\, d_{rt}$ (Lemma~\ref{lem:q-basic}(3)), summing over all $\binom{m}{2}$ pairs with $S_y = \sum_{r=1}^m y_r$ and $P = \sum_{1 \le r < t \le m} p_{rt}$ yields
\[
  2\sum_{1 \le r < t \le m} q_{rt}^{\mathrm{and}}
  \;\le\; (m - 1)\sum_{r=1}^m q(y_r) - \alpha\bigl((m - 1)S_y - 2 P\bigr).
\]
Constraint~\eqref{eq:sdp-c3} ($z \le S_y - \frac{2}{m} P$) rearranges identically to $(m - 1)S_y - 2 P \ge m z - S_y$.
Since $B > 0$, substituting eliminates $P$ completely and yields~\eqref{eq:decoupled}.
\end{proof}

\begin{proof}[Proof of Lemma~\ref{lem:eds}]
Write $f(x) = 1 - r^x = 1 - e^{-\lambda x}$ for $x \in \R$, where $\lambda \coloneqq -\ln r > 0$, so that $f'(x) = \lambda r^x > 0$, $f''(x) = -\lambda^2 r^x < 0$, and $f'''(x) = \lambda^3 r^x > 0$.
In Newton divided-difference form through the distinct nodes $0 < s < s + 1$, using $f(0) = 0$, $f[0, s] = \frac{1 - r^s}{s}$, and $f[s, s+1] = r^s(1 - r)$, we obtain
\[
  Q_s(x) \;=\; \frac{1 - r^s}{s}\,x - B_s\,x(x - s),
  \qquad
  -B_s \;=\; \frac{f[s, s+1] - f[0, s]}{s + 1} \;=\; -\frac{1 - (s+1)r^s + s r^{s+1}}{s(s+1)}.
\]
Rewriting $x(x - s) = x(x - 1) - (s - 1)x$ yields $Q_s(x) = A_s\,x - B_s\,x(x - 1)$ with $A_s = \frac{1 - r^s}{s} + (s - 1)B_s$.
Note that $Q_s''(x) \equiv -2B_s$ and $Q_s'''(x) \equiv 0$.

Since $g(x) \coloneqq f(x) - Q_s(x)$ vanishes at the three distinct points $0, s, s+1$, applying Rolle's theorem twice produces $\eta \in (0, s+1)$ with $0 = g''(\eta) = f''(\eta) + 2B_s$, hence $B_s = \frac{1}{2}\lambda^2 r^\eta > 0$.
For~\eqref{eq:eds}, equality at $c \in \{0, s, s+1\}$ holds by construction.
For any integer $c \in \Z_{\ge 0} \setminus \{0, s, s+1\}$, set $K \coloneqq \frac{f(c) - Q_s(c)}{c(c - s)(c - s - 1)}$ and consider $h(t) \coloneqq f(t) - Q_s(t) - K\,t(t - s)(t - s - 1)$.
Because $h$ vanishes at the four distinct points $\{0, s, s+1, c\}$, applying Rolle's theorem three times gives $\xi \in (0, \max(c, s+1))$ with $0 = h'''(\xi) = f'''(\xi) - 6K$, so
\[
  f(c) - Q_s(c) \;=\; \frac{\lambda^3 r^\xi}{6}\, c(c - s)(c - s - 1).
\]
On $[0, \infty)$, the cubic factor $c(c - s)(c - s - 1)$ is negative only on the open interval $(s, s+1)$, which contains no integers: for $1 \le c \le s - 1$ the signs are $(+, -, -)$, and for $c \ge s + 2$ the signs are $(+, +, +)$.
Hence $f(c) > Q_s(c)$ for all integers $c \in \Z_{\ge 0} \setminus \{0, s, s+1\}$.
Finally, since $f'' < 0$, $f$ is concave on $[0, m]$, giving the chord bound~\eqref{eq:eds-chord}: $f(c) = f\!\bigl((1 - \frac{c}{m})\cdot 0 + \frac{c}{m}\cdot m\bigr) \ge \frac{c}{m} f(m) = \frac{1 - r^m}{m}\,c$ for all $0 \le c \le m$.
(In our Lean~4 formalization \code{MaxSat45.lean}, \code{discrete\_eds\_ineq} proves the same inequality purely algebraically via discrete second differences, avoiding real logarithms and differentiation.)
\end{proof}

\begin{lemma}[Convexity/Concavity of $q$ and the Goemans--Williamson Bound]
\label{lem:q-basic}
For $q(y) = \frac{\arccos(1 - 2y)}{\pi}$ on $[0, 1]$, we have $q(0)=0$, $q(1/2)=1/2$, $q(1)=1$, $q(1 - y) = 1 - q(y)$, and $q'(y) = \frac{1}{\pi\sqrt{y(1-y)}} \ge \frac{2}{\pi}$ on $(0, 1)$.
Since $q'$ is strictly decreasing on $(0, 1/2]$ (concave) and strictly increasing on $[1/2, 1)$ (convex):
\begin{enumerate}[leftmargin=1.8em,itemsep=2pt]
  \item $q(y) \ge y$ on $[0, 1/2]$, and for $0 \le a \le c \le 1/2$, $c\, q(a) \ge a\, q(c)$.
  \item For all $y_1, y_2 \in [0, 1]$ with $y_1 + y_2 \ge 1$, $q(y_1) + q(y_2) \ge 1 + \frac{2}{\pi}(y_1 + y_2 - 1)$.
  \item For all $y \in [1/2, 1]$ and $y_0 \in [1/2, 1)$, $q(y) \ge q(y_0) + q'(y_0)(y - y_0)$.
        In particular,
        \begin{equation}
        \label{eq:gw-alpha}
          q(d) \;\ge\; \alpha\, d \qquad \forall d \in [0, 1], \qquad \alpha \;\coloneqq\; \frac{8784}{10000} = 0.8784.
        \end{equation}
\end{enumerate}
\end{lemma}
\begin{proof}
(1)~Concavity on $[0, 1/2]$ with $q(0) = 0$ and $q(1/2) = 1/2$ makes $q(y)/y$ nonincreasing on $(0, 1/2]$.
(2)~The Mean Value Theorem on $[1 - y_1, y_2]$ with $q' \ge 2/\pi$ gives $q(y_2) - (1 - q(y_1)) \ge \frac{2}{\pi}(y_1 + y_2 - 1)$.
(3)~The tangent inequality is convexity on $[1/2, 1]$. For~\eqref{eq:gw-alpha}, $d \le 1/2$ follows from $q(d) \ge d$; on $[1/2, 1]$, the tangent $L(d) = q(y_0) + q'(y_0)(d - y_0)$ at $y_0 = \frac{1 - \cos(2.331)}{2} \approx 0.844535$ ($q(y_0) = \frac{2.331}{\pi} \approx 0.741980$, $q'(y_0) = \frac{2}{\pi\sin(2.331)} \approx 0.878465$) satisfies $L(1/2) \ge 0.439318 > 0.4392 = \alpha/2$ and $L(1) \ge 0.878551 > 0.8784 = \alpha$.
\end{proof}

\begin{lemma}[Series and Pure-Algebra Tangent Bounds]
\label{lem:series}
For all $y \in [0, 1)$ and $t \in [0, 1]$:
\begin{enumerate}[leftmargin=1.8em,itemsep=2pt]
  \item $-\ln(1 - y) \ge y + \frac{y^2}{2} + \frac{y^3}{3} + \frac{y^4}{4}$, and
        $-\ln(1 - y) \ge \ln 2 + 2(y - 1/2)$.
  \item $q(t^2) = \frac{2}{\pi}\arcsin(t) \ge \frac{2}{\pi}\bigl(t + \frac{t^3}{6} + \frac{3t^5}{40}\bigr)$.
  \item For any $a, b \ge 0$, $c \in \R$, and $t, t_0 > 0$,
        $\psi(t) \coloneqq a\bigl(1 + \frac{t^2}{2} + \frac{t^4}{3} + \frac{t^6}{4}\bigr) + b\bigl(\frac{1}{t} + \frac{t}{6} + \frac{3t^3}{40}\bigr) + c$
        satisfies $\psi(t) \ge \psi(t_0) + \psi'(t_0)(t - t_0)$, where
        $\psi'(t_0) = a\bigl(t_0 + \frac{4}{3}t_0^3 + \frac{3}{2}t_0^5\bigr) + b\bigl(-\frac{1}{t_0^2} + \frac{1}{6} + \frac{9}{40}t_0^2\bigr)$.
\end{enumerate}
\end{lemma}
\begin{proof}
(1)~The derivative difference for the first is $\frac{1}{1-y} - (1+y+y^2+y^3) = \frac{y^4}{1-y} \ge 0$; the second is convexity of $-\ln(1-y)$ at $y = 1/2$.
(2)~$\arccos(1 - 2t^2) = 2\arcsin(t)$, and the derivative difference is $\frac{1}{\sqrt{1-t^2}} - (1 + \frac{t^2}{2} + \frac{3t^4}{8}) \ge 0$ since $(1 + \frac{t^2}{2} + \frac{3t^4}{8})^2(1 - t^2) = 1 - \frac{5}{8}t^6 - \frac{15}{64}t^8 - \frac{9}{64}t^{10} \le 1$.
(3)~Direct algebraic expansion gives
\begin{align*}
  \psi(t) - \psi(t_0) - \psi'(t_0)(t - t_0)
  &\;=\; a(t - t_0)^2\!\left(\frac{1}{2} + \frac{t^2 + 2t t_0 + 3t_0^2}{3} + \frac{t^4 + 2t^3 t_0 + 3t^2 t_0^2 + 4t t_0^3 + 5t_0^4}{4}\right) \\
  &\qquad +\; b(t - t_0)^2\!\left(\frac{1}{t t_0^2} + \frac{3(t + 2t_0)}{40}\right) \;\ge\; 0. \qedhere
\end{align*}
\end{proof}

\FloatBarrier
\section{Part~II: Extending to \texorpdfstring{$5/6$}{5/6} via \texorpdfstring{$\SDPHW$}{SDP\_HW} and Three-Branch Rounding}
\label{sec:part2-alg}

Part~I shows that placing most of the weight on two-stage noisy hyperplane rounding exceeds $4/5$.
To reach $5/6 = 0.833333\ldots$ while staying within $\arccos/\pi$ pairwise geometry (without $\Phi_2$ threshold rounding functions), we retain the same framework and make two modifications:
(1)~strengthen $\SDP_{4/5}$ to the Hunter--Worsley spanning-tree relaxation $\SDPHW$, which captures asymmetric heavy-overlap pairs; and
(2)~extend the two-branch scheme to a three-branch scheme incorporating odd-cubic vector rotation ($q_3$), odd-cubic independent rounding ($f$), and an orthogonal-projection hyperplane branch ($\PerpGW(1/2)$).

\subsection{Hunter--Worsley Spanning-Tree SDP Relaxation (\texorpdfstring{$\SDPHW$}{SDP\_HW})}

Over the same unit vectors $v_0, v_1, \dots, v_n \in S^n$ and shorthands $y_\ell, p_{\ell_1\ell_2}$ from~\eqref{eq:yp-def}, $\SDPHW(F)$ enforces the standard triangle inequalities
\begin{equation}
\label{eq:tri}
  0 \;\le\; p_{\ell_1,\ell_2} \;\le\; y_{\ell_1}, \qquad
  y_{\ell_1} + y_{\ell_2} - p_{\ell_1,\ell_2} \;\le\; 1
  \qquad \forall \ell_1, \ell_2,
\end{equation}
together with the \emph{Hunter--Worsley spanning-tree constraints}~\cite{Hunter76,Worsley82}: for every clause $C_j$ of length $k_j$ and every rooted spanning tree $T = (r_0, \parent, \rank)$ on $\{1,\dots,k_j\}$ (witnessed by $\rank(\parent(u)) < \rank(u)$ for all $u \neq r_0$),
\begin{equation}
\label{eq:hw_tree}
  z_j \;\le\; \sum_{r=1}^{k_j} y_{\ell_{j,r}} \;-\; \sum_{r \neq r_0} p_{\ell_{j,r},\, \ell_{j,\parent(r)}}.
\end{equation}
Note that $\SDPHW(F)$ strictly strengthens $\SDP_{4/5}(F)$: averaging the $m$ star trees of~\eqref{eq:hw_tree} immediately recovers~\eqref{eq:sdp-c3}, and dropping the non-negative tree sum recovers~\eqref{eq:sdp-c2}.
Boolean soundness holds because for any assignment $\sigma$ satisfying $C_j$, picking the satisfied literal $v \in C_j$ of minimum $\rank(v)$ yields either $v = r_0$ ($a_{r_0} = 1$) or $a_{\parent(v)} = 0$ ($a_v - a_v a_{\parent(v)} = 1$), while every other term $a_r - a_r a_{\parent(r)} \ge 0$.
Although~\eqref{eq:hw_tree} lists $k_j^{k_j - 2}$ trees per clause, finding the most violated tree is simply a Maximum Spanning Tree problem over edge weights $p_{rt}$ (solvable in $O(k_j^2)$ via Prim's algorithm, or equivalently written as an explicit $O(k_j^3)$-variable linear system via Martin's extended spanning-tree formulation~\cite{Martin91}).

For each clause $C$ of length $k$ and non-empty subset $S \subseteq \{1,\dots,k\}$, define the subset relaxation value
\[
  z_{\mathrm{sub}}(S) \;=\; \inf \Bigl( \{1\} \cup \bigl\{\, \sum_{r \in S} y_r - \sum_{r \in S \setminus \{r_0\}} p_{r, \parent(r)} : T \text{ spanning tree on } S \,\bigr\} \Bigr),
\]
with $z_{\mathrm{sub}}(\emptyset) = 0$.
Attaching any leaf $r \in S$ to any $t \in S \setminus \{r\}$ gives the exact leaf-pruning inequality
\begin{equation}
\label{eq:leaf}
  z_{\mathrm{sub}}(S) \;\le\; z_{\mathrm{sub}}(S \setminus \{r\}) + (y_r - p_{rt}).
\end{equation}

\subsection{The Three-Branch Rounding Algorithm \textsf{Alg-5/6}}

Given a feasible solution $\mathrm{sol} = (v_0, v, z)$ of $\SDPHW(F)$ with $y_i = \frac{1 + v_0 \cdot v_i}{2}$, embed $v_0$ and orthogonalized unit vectors $\tilde{v}_1, \dots, \tilde{v}_n$ in $\R^{2n+1}$ by setting
\[
  \tilde{v}_0 = (v_0, 0_n), \qquad
  \tilde{v}_i = \begin{cases}
    \Bigl(\dfrac{v_i - (v_0 \cdot v_i) v_0}{\sqrt{1 - (v_0 \cdot v_i)^2}},\, 0_n\Bigr) & \text{if } |v_0 \cdot v_i| < 1,\\[8pt]
    (0_{n+1},\, e_i) & \text{if } |v_0 \cdot v_i| = 1,
  \end{cases}
\]
where $e_i \in \R^n$ is the $i$-th standard basis vector.
Assigning distinct auxiliary basis vectors $(0_{n+1}, e_i)$ to degenerate variables ($|v_0 \cdot v_i| = 1$, i.e., $y_i \in \{0, 1\}$) is done specifically so that the embedded vectors $\tilde{v}_1, \dots, \tilde{v}_n$ remain unit-norm, orthogonal to $\tilde{v}_0$, and pairwise orthogonal whenever at least one of two distinct variables is degenerate (both to non-degenerate vectors, whose last $n$ coordinates vanish, and to other degenerate vectors, since $e_i \cdot e_j = 0$ for $i \neq j$).
Consequently, $\|\tilde{v}_0\| = \|\tilde{v}_i\| = 1$, $\tilde{v}_0 \cdot \tilde{v}_i = 0$, and for any two literals $\ell_1, \ell_2$ on distinct variables,
\begin{equation}
\label{eq:rho}
  \tilde{v}_{\ell_1} \cdot \tilde{v}_{\ell_2} \;=\; \rho(y_{\ell_1}, y_{\ell_2}, p_{\ell_1,\ell_2}) \;\coloneqq\;
  \begin{cases}
    \dfrac{p_{\ell_1,\ell_2} - y_{\ell_1} y_{\ell_2}}{\sqrt{y_{\ell_1}(1-y_{\ell_1})}\sqrt{y_{\ell_2}(1-y_{\ell_2})}} & \text{if } 0 < y_{\ell_1}, y_{\ell_2} < 1,\\[8pt]
    0 & \text{otherwise.}
  \end{cases}
\end{equation}
Define the clamped odd-cubic target marginal $q_3 : [0,1] \to [0,1]$ and rotation cosines/sines:
\begin{align}
  q_{3,\mathrm{raw}}(y) &\;=\; \frac{1}{2} + \frac{143}{200}\Bigl(y - \frac{1}{2}\Bigr) + \frac{27}{20}\Bigl(y - \frac{1}{2}\Bigr)^3, \qquad
  q_3(y) \;=\; \max\bigl(0, \min(1, q_{3,\mathrm{raw}}(y))\bigr), \label{eq:q3} \\
  \cs(y) &\;=\; \sin\Bigl(\pi\bigl(q_3(y) - \tfrac{1}{2}\bigr)\Bigr), \qquad
  \sn(y) \;=\; \cos\Bigl(\pi\bigl(q_3(y) - \tfrac{1}{2}\bigr)\Bigr), \label{eq:cssn}
\end{align}
and form the rotated unit vectors $w_i = \cs(y_i)\tilde{v}_0 + \sn(y_i)\tilde{v}_i \in \R^{2n+1}$.
By odd symmetry $q_3(1-y) = 1 - q_3(y)$, signed literal vectors satisfy $w_\ell = \cs(y_\ell)\tilde{v}_0 + \sn(y_\ell)\tilde{v}_\ell$, with exact single-literal marginal $1 - \frac{\arccos(\tilde{v}_0 \cdot w_\ell)}{\pi} = q_3(y_\ell)$ and distinct-variable pairwise inner product
\begin{equation}
\label{eq:dot3}
  w_{\ell_1} \cdot w_{\ell_2} \;=\; \operatorname{dot}_3(y_{\ell_1}, y_{\ell_2}, p_{\ell_1,\ell_2}) \;\coloneqq\; \cs(y_{\ell_1})\cs(y_{\ell_2}) + \sn(y_{\ell_1})\sn(y_{\ell_2})\,\rho(y_{\ell_1}, y_{\ell_2}, p_{\ell_1,\ell_2}).
\end{equation}

\begin{algbox}{Algorithm \textsf{Alg-5/6}: Three-Branch Rounding for $\SDPHW$}
Given a feasible solution $\mathrm{sol} = (v_0, v, z)$ of $\SDPHW(F)$, independently select one of three branches:
\begin{itemize}[leftmargin=1.5em,itemsep=2pt]
  \item \emph{Branch 1 (prob.\ $w_1 = \frac{1}{10}$): Independent odd-cubic rounding.}
  Set each variable $x_i = \mathrm{true}$ independently with probability
  \[
    f(y_i) \;=\; \frac{1}{2} + \frac{23}{25}\Bigl(y_i - \frac{1}{2}\Bigr) - \frac{3}{50}\Bigl(y_i - \frac{1}{2}\Bigr)^3 \in \Bigl[\frac{19}{400},\, \frac{381}{400}\Bigr].
  \]
  \item \emph{Branch 2 (prob.\ $w_2 = \frac{11}{500}$): Orthogonal hyperplane rounding $\PerpGW(1/2)$.}
  Draw $g \sim \mathcal{N}(0, I_{2n+1})$ and set $x_i = \mathrm{true} \iff \bigl((g \cdot \tilde{v}_0 \ge 0) \leftrightarrow (g \cdot \tilde{v}_i \ge 0)\bigr)$.
  \item \emph{Branch 3 (prob.\ $w_3 = \frac{439}{500}$): Noisy rotated hyperplane rounding $\NoisyRotGW(q_3, a_0 = \frac{83}{100})$.}
  Draw $g \sim \mathcal{N}(0, I_{2n+1})$, form the first-stage assignment $\sigma_i = \bigl((g \cdot \tilde{v}_0 \ge 0) \leftrightarrow (g \cdot w_i \ge 0)\bigr)$, and independently keep $\tau_i = \sigma_i$ with probability $a_0 = \frac{83}{100}$ (flipping with probability $\frac{17}{100}$).
\end{itemize}
\end{algbox}

\section{Three Additional Structural Theorems Behind the \texorpdfstring{$5/6$}{5/6} Analysis}
\label{sec:theorems}

Reusing Lemma~\ref{lem:eds} (quadratic $\mathrm{EDS}$~\eqref{eq:eds} for $s \ge 1$ and the linear secant bound~\eqref{eq:eds-chord}, indexed by $s = 0$) directly on Branch~3 with $a_0 = \frac{83}{100}$ ($r = \frac{17}{83}$), the $5/6$ proof introduces three additional structural theorems.
Throughout this section, fix a clause $C$ and subset $S \subseteq \{1,\dots,k\}$ of size $m = |S| \ge 3$, and write $S_y = \sum_{r \in S} y_r$, $P = \sum_{\{r,t\} \subset S} p_{rt}$, $u(y) = 1 - f(y)$, $h(y) = -\ln u(y)$, and $X = \sum_{r \in S} h(y_r)$.

\subsection{Optimal \texorpdfstring{$(2m+2)$}{(2m+2)} Heavy-Edge Spanning-Tree Inequality}

Standard star-tree averaging $Q_1 = S_y - \frac{2}{m} P$ (used in Part~I) loses sharpness on asymmetric $m$-clauses where one heavy pair $(a, b)$ carries large overlap $p_{ab} = p_{\max}$ while the remaining pairs are small.

\begin{theorem}[Heavy-Edge Spanning-Tree Bound; \code{zSubHW\_pmax\_tree}]
\label{thm:pmax_tree}
For any subset $S$ with $m = |S| \ge 3$ and any distinct pair $a, b \in S$,
\begin{equation}
\label{eq:Q2}
  z_{\mathrm{sub}}(S) \;\le\; Q_2(S, a, b) \;\coloneqq\; S_y \;-\; \frac{2}{m+1}\, P \;-\; \frac{m-1}{m+1}\, p_{ab}.
\end{equation}
\end{theorem}
\begin{proof}
Let $U = S \setminus \{a, b\}$ ($|U| = m - 2$). Consider $2m + 2$ spanning trees on $S$:
$3$ copies of the star rooted at $a$ (edge sum $p_{ab} + \sum_{u \in U} p_{ua}$);
$3$ copies of the star rooted at $b$ (edge sum $p_{ab} + \sum_{u \in U} p_{ub}$);
for each $u \in U$, the tree with root $u$, path $b \to a \to u$, and all $r \in U \setminus \{u\}$ attached to $u$ (edge sum $p_{ab} + p_{au} + \sum_{r \in U\setminus\{u\}} p_{ru}$);
and symmetrically for each $u \in U$, the tree with $a \to b \to u$ (edge sum $p_{ab} + p_{bu} + \sum_{r \in U\setminus\{u\}} p_{ru}$).
Summing all $2m + 2$ tree inequalities gives $(2m + 2) z_{\mathrm{sub}}(S) \le (2m + 2) S_y - E$, where
\[
  E \;=\; (6 + 2(m - 2)) p_{ab} + 4 \sum_{u \in U} (p_{ua} + p_{ub}) + 2 \sum_{u \in U} \sum_{r \in U \setminus \{u\}} p_{ru}
  \;=\; 4 P + 2(m - 1) p_{ab},
\]
since $2P = 2 p_{ab} + 2\sum_{u \in U}(p_{ua} + p_{ub}) + \sum_{u \in U}\sum_{r \in U\setminus\{u\}} p_{ru}$.
Dividing by $2m + 2$ yields~\eqref{eq:Q2}.
\end{proof}

\subsection{Global Antipodal Symmetry and All-\texorpdfstring{$m$}{m} Girard Theorem for \texorpdfstring{$\PerpGW(1/2)$}{PerpGW(1/2)}}

\begin{theorem}[Antipodal Symmetry \& All-$m$ Girard Bound; \code{perpGW\_pmf\_compl}, \code{perpGW\_girard\_all\_m}]
\label{thm:girard}
Under Branch~2 ($\PerpGW(1/2)$):
\begin{enumerate}[leftmargin=1.8em,itemsep=2pt]
  \item Every assignment $\sigma \in \{\mathrm{false}, \mathrm{true}\}^n$ satisfies $\Prob_{\PerpGW}[\neg\sigma] = \Prob_{\PerpGW}[\sigma]$.
  \item For every clause $C$ and subset $S$ with $m = |S| \ge 3$,
  \begin{equation}
  \label{eq:girard_all_m}
    \Prob_{\PerpGW}[\mathrm{sat}(S)] \;\ge\; \frac{1}{2} \;+\; \frac{3}{4 \binom{m}{2}} \sum_{\{r,t\}\subset S} \frac{\arccos(\rho_{rt})}{\pi}.
  \end{equation}
\end{enumerate}
\end{theorem}
\begin{proof}
(1)~The Householder reflection $R(g) = g - 2(\tilde{v}_0 \cdot g)\tilde{v}_0$ across $\tilde{v}_0^\perp$ is orthogonal, so it preserves the standard Gaussian measure $\mathcal{N}(0, I_{2n+1})$. Outside the null hyperplane $\{g \cdot \tilde{v}_0 = 0\}$, $R$ flips the sign of $g \cdot \tilde{v}_0$ while fixing every $g \cdot \tilde{v}_i$ (as $\tilde{v}_i \perp \tilde{v}_0$), mapping the rounding cone of $\neg\sigma$ onto that of $\sigma$.

(2)~For any three literals $r, t, w \in S$, checking all $8$ Boolean combinations gives the exact identity
\[
  \mathbf{1}[\neg\ell_r \land \neg\ell_t \land \neg\ell_w] + \mathbf{1}[\ell_r \land \ell_t \land \ell_w]
  \;=\; 1 - \frac{\mathbf{1}[\ell_r \neq \ell_t] + \mathbf{1}[\ell_r \neq \ell_w] + \mathbf{1}[\ell_t \neq \ell_w]}{2}.
\]
By part~(1), $\Prob[\neg\ell_r \land \neg\ell_t \land \neg\ell_w] = \Prob[\ell_r \land \ell_t \land \ell_w]$. Taking expectations and using $\Prob[\ell_u \neq \ell_v] = \arccos(\rho_{uv})/\pi$ yields Girard's spherical-triangle bound $\Prob_{\PerpGW}[\mathrm{sat}(S)] \ge \frac{1}{2} + \frac{1}{4\pi}(\arccos\rho_{rt} + \arccos\rho_{rw} + \arccos\rho_{tw})$.
Averaging over all $\binom{m}{3}$ triples counts each of the $\binom{m}{2}$ pairs equally, yielding~\eqref{eq:girard_all_m}.
\end{proof}

\subsection{Box-Local Leaf Pruning and Four-Corner Bilinear S-Procedure}

Write $\alpha_{56} = \frac{833334}{1000000}$ and $\mathrm{algProb}_{56}(S) = \frac{1}{10}(1 - e^{-X}) + \frac{11}{500}\Prob_{\PerpGW}[\mathrm{sat}(S)] + \frac{439}{500}\Prob_{\NoisyRotGW}[\mathrm{sat}(S)]$.

\begin{theorem}[Box-Local Leaf Pruning; \code{step\_m\_case\_prune\_box\_56}]
\label{thm:prune}
Suppose by induction that $\alpha_{56}\, z_{\mathrm{sub}}(S') \le \mathrm{algProb}_{56}(S')$ for every $S' \subset S$ of size $|S|-1 \ge 1$.
Suppose $S$ lies in a box $X \in [X_a, X_b]$, $S_y \le S_b$, with slack $d_{\mathrm{box}} \le \frac{989}{1000} - \alpha_{56} \min(1, S_b)$ and bounds $e^{-X_a} \le e_{X_a}^{\mathrm{hi}}$ and $e_{X_b}^{\mathrm{lo}} \le e^{-X_b}$.
If there exist $r \in S$, $t \in S \setminus \{r\}$, and $u_{\mathrm{hi}} > 0$ with $u(y_r) \le u_{\mathrm{hi}}$ such that
\begin{equation}
\label{eq:prune_gap}
  y_r - p_{rt} \;\le\; \frac{17\, d_{\mathrm{box}}\, u_{\mathrm{hi}} + 10\, e_{\mathrm{use}}\bigl(\frac{83}{100} - u_{\mathrm{hi}}\bigr)}{83\, \alpha_{56}\, u_{\mathrm{hi}}},
  \qquad e_{\mathrm{use}} \coloneqq \begin{cases} e_{X_b}^{\mathrm{lo}} & \text{if } u_{\mathrm{hi}} \le \frac{83}{100}, \\ \min(u_{\mathrm{hi}}, e_{X_a}^{\mathrm{hi}}) & \text{otherwise,} \end{cases}
\end{equation}
then $\alpha_{56}\, z_{\mathrm{sub}}(S) \le \mathrm{algProb}_{56}(S)$.
\end{theorem}
\begin{proof}
Assume for contradiction that $\mathrm{algProb}_{56}(S) < \alpha_{56}\, z_{\mathrm{sub}}(S) \le \alpha_{56}\min(1, S_b)$.
Let $S' = S \setminus \{r\}$, $U = e^{-X} = u(y_r) U'$, and $\delta = 1 - \Prob_{\NoisyRotGW}[\mathrm{sat}(S')]$.
Because adding literal $r$ multiplies conditional failure by $a_0 = \frac{83}{100}$ or $1 - a_0 = \frac{17}{100} \le a_0$, we have $\Prob_{\NoisyRotGW}[\mathrm{sat}(S)] - \Prob_{\NoisyRotGW}[\mathrm{sat}(S')] \ge \frac{17}{100}\delta$ and $\Prob_{\NoisyRotGW}[\mathrm{sat}(S)] \ge 1 - \frac{83}{100}\delta$.
Combined with $\Prob_{\PerpGW}[\mathrm{sat}(S)] \ge \frac{1}{2}$, this gives $\frac{439}{500}\frac{83}{100}\delta > d_{\mathrm{box}} - \frac{1}{10}U$.
Therefore the total increment $G = \mathrm{algProb}_{56}(S) - \mathrm{algProb}_{56}(S')$ satisfies
\[
  G \;\ge\; \frac{1}{10}(U' - U) + \frac{439}{500}\cdot\frac{17}{100}\,\delta
    \;>\; \frac{17}{83} d_{\mathrm{box}} + \frac{1}{10} U\Bigl(\frac{1}{u_{\mathrm{hi}}} - \frac{100}{83}\Bigr)
    \;\ge\; \alpha_{56}(y_r - p_{rt})
\]
by~\eqref{eq:prune_gap}.
By induction on $S'$ and leaf pruning~\eqref{eq:leaf}, $\mathrm{algProb}_{56}(S) = \mathrm{algProb}_{56}(S') + G > \alpha_{56}(z_{\mathrm{sub}}(S') + y_r - p_{rt}) \ge \alpha_{56} z_{\mathrm{sub}}(S)$, a contradiction.
\end{proof}

Taking $X_a = 0$, $d_{\mathrm{box}} = \frac{155666}{1000000}$, $u_{\mathrm{hi}} = e_{\mathrm{use}} = \frac{381}{400}$ closes every clause containing a literal with $y_r \le \frac{8}{512} = \frac{1}{64}$; locally inside any box, any unpruned pair must satisfy $p_{rt} \le y_r - \operatorname{gap}_{\mathrm{box}}(u_{\mathrm{hi}}(y_r))$, tightening the feasible pair domain.

\begin{theorem}[Master Bilinear S-Procedure Reduction; \code{step\_m\_slice\_sound\_56}]
\label{thm:slice}
Fix a subset $S$ of size $m = |S| \ge 3$ (with $n_p = \binom{m}{2} = \frac{m(m-1)}{2}$ unordered pairs), a box $[S_a, S_b] \times [X_a, X_b]$, a $p_{\max}$-stratum $[g_a, g_b]$, a regime $\mathrm{reg} \in \{0, 1, 2\}$ comparing $(Q_1, Q_2)$ against $1$, a secant line $L_e + K_e X \le 1 - e^{-X}$ on $[X_a, X_b]$, convex combinations of Branch~2 bounds (Girard Theorem~\ref{thm:girard}, constant $1/2$, Dawson--Sankoff) with aggregated pairwise coefficients $(c_{0,2}, c_{\mathrm{ac},2})$ and Branch~3 bounds (Lemma~\ref{lem:eds}, quadratic $\mathrm{EDS}$~\eqref{eq:eds} and linear secant~\eqref{eq:eds-chord}) with aggregated pairwise coefficients $(c_{0,3}, c_{q,3}, c_{\mathrm{ac},3})$, and non-negative S-procedure multipliers on $(S_y - S_a, S_b - S_y)$, $(X - X_a, X_b - X)$, $(S_y - S_a)(S_b - S_y)$, $(X - X_a)(X_b - X)$, squares $(S_y - S_\bullet)^2, (X - X_m)^2$, and the four bilinear corners $(S_y - S_a, S_b - S_y) \times (X - X_a, X_b - X)$ yielding aggregated scalar coefficients $(C_{\mathrm{const}}, C_{S_y}, C_P, C_X, C_{S_y^2}, C_{X^2}, C_{\mathrm{cr}})$.
Define the explicit symmetric two-variable form
\begin{align*}
  F(y_1, y_2, p)
  &\;=\; \bigl(\tfrac{1}{10} L_e + c_{0,2} + c_{0,3} - C_{\mathrm{const}}\bigr)
    - \tfrac{m}{2} C_{S_y}\,(y_1 + y_2) - n_p C_P\, p \\
  &\quad + \tfrac{m}{2}\bigl(\tfrac{1}{10} K_e - C_X\bigr)\bigl(h(y_1) + h(y_2)\bigr)
    + c_{q,3}\bigl(q_3(y_1) + q_3(y_2)\bigr) \\
  &\quad + c_{\mathrm{ac},3}\,\frac{\arccos(\mathrm{dot}_3(y_1, y_2, p))}{\pi}
    + c_{\mathrm{ac},2}\,\frac{\arccos(\rho(y_1, y_2, p))}{\pi} \\
  &\quad - \tfrac{m}{2} C_{S_y^2}\,(y_1^2 + y_2^2) - m(m-1) C_{S_y^2}\, y_1 y_2 \\
  &\quad - \tfrac{m}{2} C_{X^2}\bigl(h(y_1)^2 + h(y_2)^2\bigr) - m(m-1) C_{X^2}\, h(y_1) h(y_2) \\
  &\quad - \tfrac{m}{2} C_{\mathrm{cr}}\bigl(y_1 h(y_1) + y_2 h(y_2)\bigr) - n_p C_{\mathrm{cr}}\bigl(y_1 h(y_2) + y_2 h(y_1)\bigr).
\end{align*}
If $F(y_1, y_2, p) \ge 0$ holds over all feasible pairs $(y_1, y_2, p)$ in the slice (including the box-local pruning cap from Theorem~\ref{thm:prune}), then $\alpha_{56}\, z_{\mathrm{sub}}(S) \le \mathrm{algProb}_{56}(S)$ for \emph{every} $m$-literal asymmetric configuration in that slice.
\end{theorem}
\begin{proof}[Proof sketch]
Averaging over all $n_p = \frac{m(m-1)}{2}$ unordered pairs $\{r,t\} \subset S$ applies three exact identities:
$\frac{1}{n_p}\sum_{r < t} (a_r + a_t) = \frac{2}{m}\sum_{r \in S} a_r$,
$(\sum_{r \in S} a_r)^2 = \sum_{r \in S} a_r^2 + 2\sum_{r < t} a_r a_t = \frac{1}{n_p}\sum_{r < t}\bigl(\frac{m}{2}(a_r^2 + a_t^2) + m(m-1) a_r a_t\bigr)$, and
$\bigl(\sum_{r \in S} a_r\bigr)\bigl(\sum_{r \in S} b_r\bigr) = \frac{1}{n_p}\sum_{r < t}\bigl(\frac{m}{2}(a_r b_r + a_t b_t) + n_p(a_r b_t + a_t b_r)\bigr)$.
Hence $\frac{1}{n_p}\sum_{r < t} F(y_r, y_t, p_{rt})$ equals the exact lower bound on $\mathrm{algProb}_{56}(S) - \alpha_{56} z_{\mathrm{sub}}(S)$ minus the non-negative S-procedure penalty; non-negativity of every summand therefore implies $\mathrm{algProb}_{56}(S) \ge \alpha_{56} z_{\mathrm{sub}}(S)$.
\end{proof}

\section{Complete \texorpdfstring{$5/6$}{5/6} Case Analysis Across All Clause Lengths \texorpdfstring{$k \ge 1$}{k >= 1}}
\label{sec:cases}

We verify $\alpha_{56}\, z_{\mathrm{sub}}(\{1,\dots,k\}) \le \mathrm{algProb}_{56}(\{1,\dots,k\})$ ($\alpha_{56} = \frac{833334}{1000000}$) across all $k \ge 1$ in four regimes:

\paragraph{Regime 1: Unit Clauses ($k = 1$, analytic).}
Using $z_j \le y$, $\Prob_{\PerpGW}[\mathrm{sat}] = \frac{1}{2}$, and $\Prob_{\NoisyRotGW}[\mathrm{sat}] = \frac{17}{100} + \frac{33}{50} q_3(y)$, on the unclamped region $q_{3,\mathrm{raw}}(y) \in [0, 1]$ we have the exact algebraic factorization in $t = y - \frac{1}{2} \in [-\frac{1}{2}, \frac{1}{2}]$:
\begin{align*}
  \frac{1}{10} f(y) + \frac{11}{1000} + \frac{439}{500}\Bigl(\frac{17}{100} + \frac{33}{50} q_{3,\mathrm{raw}}(y)\Bigr) - \frac{833334}{1000000} y
  &\;=\; \Bigl(t - \frac{3}{8}\Bigr)^2 \Bigl(\frac{388149}{500000} t + \frac{1164447}{2000000}\Bigr) \\
  &\qquad + \frac{186601}{128000000} + \frac{79187}{160000000} t \;>\; 0,
\end{align*}
and the two clamped tails ($y \le 8/512$ and $y \ge 504/512$) follow directly from the monotonicity of $f$.

\paragraph{Regime 2: Binary Clauses ($k = 2$, $237$ leaves).}
For $S = \{r, t\}$, $z_{\mathrm{sub}}(S) \le \min(1, y_r + y_t - p_{rt})$, $\Prob_{\PerpGW} = \frac{1}{2}(1 + \arccos(\rho_{rt})/\pi)$, and
\[
  \Prob_{\NoisyRotGW}[\mathrm{sat}(\{r,t\})] \;=\; \Bigl(1 - \Bigl(\frac{83}{100}\Bigr)^2\Bigr) + \frac{33}{100}\bigl(q_3(y_r) + q_3(y_t)\bigr) + \frac{1089}{5000}\frac{\arccos(\operatorname{dot}_3(y_r,y_t,p_{rt}))}{\pi}.
\]
An adaptive 2D quadtree in $(y_1, y_2)$ with exact piecewise-linear $p$-subdivision closes the entire feasible triangle using $237$ leaves.

\paragraph{Regime 3: Intermediate Clauses ($3 \le k \le 11$, strong induction + $150{,}755$ leaves).}
By strong induction on $m = |S| \in \{3, \dots, 11\}$:
(1)~if any $y_r \le 8/512$, Theorem~\ref{thm:prune} handles $S$ directly;
(2)~if any $y_r \ge y_{\max}(m)$ (Table~\ref{tab:certs}), the single-literal power bound handles $S$ directly;
(3)~otherwise all $y_r \in (8/512, y_{\max}(m))$, and partitioning $p_{\max}$ into strata $[g_a, g_b]$ and the $(S_y, X)$ plane into adaptive boxes closes every box by Jensen infeasibility (\code{J}), regime infeasibility (\code{F}), box-local pruning (\code{B}), or certified bilinear S-procedure slices (\code{L}) via Theorem~\ref{thm:slice}.
Table~\ref{tab:certs} summarizes the exact certificate counts.

\begin{table}[t]
\centering
\footnotesize
\setlength{\tabcolsep}{5pt}
\begin{tabular}{@{}rrrrrrrr@{}}
\toprule
$m$ & $y_{\max}(m)$ & Strata & Slices (\code{L}) & Jensen (\code{J}) & Infeas (\code{F}) & Prune (\code{B}) & Quadtree Leaves \\
\midrule
$2$  & $512/512$ & --- & --- & --- & --- & --- & $237$ \\
$3$  & $470/512$ & $2$  & $40$  & $19$  & $5$  & $0$ & $11{,}852$ \\
$4$  & $445/512$ & $13$ & $314$ & $141$ & $49$ & $0$ & $116{,}570$ \\
$5$  & $413/512$ & $4$  & $85$  & $34$  & $17$ & $0$ & $18{,}765$ \\
$6$  & $372/512$ & $1$  & $13$  & $4$   & $2$  & $0$ & $1{,}716$ \\
$7$  & $319/512$ & $1$  & $8$   & $2$   & $1$  & $0$ & $1{,}168$ \\
$8$  & $254/512$ & $1$  & $5$   & $0$   & $1$  & $2$ & $468$ \\
$9$  & $183/512$ & $1$  & $2$   & $0$   & $1$  & $0$ & $140$ \\
$10$ & $113/512$ & $1$  & $2$   & $0$   & $1$  & $0$ & $56$ \\
$11$ & $49/512$  & $1$  & $2$   & $0$   & $1$  & $0$ & $20$ \\
\midrule
Total & --- & $25$ & $471$ & $200$ & $78$ & $2$ & $150{,}992$ \\
\bottomrule
\end{tabular}
\caption{Certificate breakdown for $2 \le m \le 11$ verified inside Lean~4.27.0's kernel and replayed by \code{replay\_leaves\_56.py} ($282{,}587$ total $p$-segments; the $78$ \code{Infeas (F)} entries comprise $69$ active checked nodes plus $9$ unused $g_a = 0$ regime-$2$ placeholders, one per $3 \le m \le 11$).}
\label{tab:certs}
\end{table}

\paragraph{Regime 4: Long Clauses ($k \ge 12$, analytic).}
Since $u(y_r) \le \frac{381}{400}$, $\Prob_{\PerpGW}[\mathrm{sat}(C)] \ge \frac{1}{2}$, and $\Prob_{\NoisyRotGW}[\mathrm{sat}(C)] \ge 1 - (\frac{83}{100})^k$, every clause of length $k \ge 12$ satisfies
\begin{align*}
  \mathrm{algProb}_{56}(C)
  &\;\ge\; \frac{1}{10}\!\left(1 - \Bigl(\frac{381}{400}\Bigr)^{12}\right) + \frac{11}{1000} + \frac{439}{500}\!\left(1 - \Bigl(\frac{83}{100}\Bigr)^{12}\right) \\
  &\;\approx\; 0.83938 \;>\; \frac{833334}{1000000} \;>\; \frac{5}{6}.
\end{align*}

\section{Polynomial-Time Execution, Derandomization, and Lean~4 Auditability}
\label{sec:poly-lean}

\subsection{Polynomial-Time Implementation and Derandomization (Proof of Corollary~\ref{cor:poly-det})}

\begin{proof}[Proof of Corollary~\ref{cor:poly-det}]
Assume without loss of generality that $W_{\mathrm{tot}} = \sum_{j=1}^M w_j > 0$ (otherwise any assignment attains $\OPT(F) = 0$).
Since a uniform random assignment satisfies every non-empty clause with probability at least $1/2$, we have $\OPT(F) \ge \frac{1}{2} W_{\mathrm{tot}}$, i.e., $W_{\mathrm{tot}} \le 2\,\OPT(F)$.
Whereas Theorems~\ref{thm:human45} and~\ref{thm:main56} (and our Lean~4 formalization) hold over arbitrary non-negative real clause weights $w_j \in \mathbb{R}_{\ge 0}$, Corollary~\ref{cor:poly-det} takes non-negative rational clause weights $w_j \in \mathbb{Q}_{\ge 0}$ whose binary bit-lengths enter the input encoding size $L(F)$.

\emph{Step 1: Exact SDP feasibility with $O(\varepsilon)$ objective loss.}
Fix a target relative SDP loss $\varepsilon \in (0, 10^{-3}]$ and set
\[
  \eta \;=\; \frac{\varepsilon}{2},
  \qquad
  \gamma \;=\; \frac{\varepsilon}{64},
  \qquad
  \tau \;=\; \frac{\varepsilon}{64(n + 1)}.
\]
For Part~I, $\SDP_{4/5}(F)$ has one $(n+1)\times(n+1)$ positive semidefinite matrix $X \succeq 0$ and at most $2M$ linear inequalities; for Part~II, $\SDPHW(F)$ adds $O(n^2)$ triangle inequalities~\eqref{eq:tri} plus the spanning-tree constraints~\eqref{eq:hw_tree}, which admit an $O(k_j^2)$ Prim Maximum Spanning Tree separation oracle (or Martin's explicit $O(k_j^3)$ extended formulation~\cite{Martin91}).
Using the ellipsoid method~\cite{GLS88,GW95} with additive tolerance $\gamma$ (requiring $\poly(L(F), \log(1/\gamma))$ time), we obtain a symmetric rational matrix $\widehat{X} \in \mathbb{Q}^{(n+1)\times(n+1)}$ and $\hat{z} \in \mathbb{Q}^M$ satisfying
$\sum_{j=1}^M w_j \hat{z}_j \ge \OPT(F) - \gamma W_{\mathrm{tot}}$,
$\lambda_{\min}(\widehat{X}) \ge -\gamma$,
$|\widehat{X}_{ii} - 1| \le \gamma$ for all $0 \le i \le n$,
and violation at most $\gamma$ on every linear inequality (including all distinct-variable triangle inequalities~\eqref{eq:tri} and all clause constraints).

First form $\widehat{X}^{(1)}$ by overwriting the diagonal with $\widehat{X}^{(1)}_{ii} = 1$ while keeping off-diagonal entries unchanged.
By Weyl's inequality, $\lambda_{\min}(\widehat{X}^{(1)}) \ge -2\gamma$; considering $2\times 2$ principal submatrices also yields $|\widehat{X}^{(1)}_{0i}| \le 1 + 2\gamma$.
Next apply explicit Slater shrinkage toward the identity matrix $I_{n+1}$:
\[
  X' \;=\; (1 - \eta)\widehat{X}^{(1)} + \eta I_{n+1}.
\]
Note that $X'_{ii} = 1$ identically and $\lambda_{\min}(X') \ge (1 - \eta)(-2\gamma) + \eta > \frac{\eta}{2} = \frac{\varepsilon}{4} > 0$.
At $I_{n+1}$, every literal has $y_\ell(I) = \frac{1}{2}$ and every pair of literals on \emph{distinct} variables has $p_{\ell_1\ell_2}(I) = \frac{1}{4}$, so each of the three distinct-variable triangle inequalities in~\eqref{eq:tri} holds with slack $\frac{1}{4}$ at $I_{n+1}$, and hence holds at $X'$ with strict slack at least $\frac{\eta}{4} - (1-\eta)\gamma \ge \frac{7}{64}\varepsilon$.
Similarly, every clause tree value at $I_{n+1}$ equals $\frac{k_j}{2} - \frac{k_j - 1}{4} = \frac{k_j + 1}{4} \ge \frac{1}{2}$ (and $S_y(I) = \frac{m_j}{2} \ge \frac{1}{2}$, $S_y(I) - \frac{2}{m_j}P(I) = \frac{m_j + 1}{4} \ge \frac{3}{4}$).

Because $X'$ is strictly positive definite with $\lambda_{\min}(X') > \frac{\varepsilon}{4}$, finite-precision Cholesky factorization produces in $\poly(n, \log(1/(\varepsilon\tau)))$ time a rational matrix $\widetilde{V} \in \mathbb{Q}^{(n+1)\times(n+1)}$ with rows $\tilde{u}_0, \dots, \tilde{u}_n$ satisfying $\|\widetilde{V}\widetilde{V}^\top - X'\|_\infty \le \tau$.
Define the \emph{exact} real unit vectors $v_i \coloneqq \tilde{u}_i / \|\tilde{u}_i\|_2 \in S^n$ for $i = 0, \dots, n$.
Since $|\|\tilde{u}_i\|_2^2 - 1| \le \tau \le \frac{1}{3}$ implies $\|\tilde{u}_i\|_2 \|\tilde{u}_j\|_2 \in [1 - \tau, 1 + \tau]$ and $|X'_{ij}| \le 1$, we have for all $i, j$:
\[
  |v_i \cdot v_j - X'_{ij}|
  \;\le\; \frac{|\tilde{u}_i \cdot \tilde{u}_j - X'_{ij}|}{\|\tilde{u}_i\|_2 \|\tilde{u}_j\|_2}
          + |X'_{ij}|\left|\frac{1}{\|\tilde{u}_i\|_2 \|\tilde{u}_j\|_2} - 1\right|
  \;\le\; \frac{2\tau}{1 - \tau} \;\le\; 3\tau.
\]
Consequently, $|y_\ell(v) - y_\ell(X')| \le \frac{3}{2}\tau$ and $|p_{\ell_1\ell_2}(v) - p_{\ell_1\ell_2}(X')| \le \frac{9}{4}\tau$ for distinct-variable pairs.
Each distinct-variable triangle inequality in~\eqref{eq:tri} shifts by at most $\frac{21}{4}\tau \le \frac{21\varepsilon}{256(n+1)} < \frac{7}{64}\varepsilon$, so all distinct-variable triangle inequalities hold \emph{exactly} for $v$.
For same-variable pairs, exact unit norm $\|v_i\|_2 = 1$ gives $p_{\ell,\ell}(v) = y_\ell(v)$ and $p_{\ell,\neg\ell}(v) = 0$, so~\eqref{eq:tri} holds identically.
Moreover, every variable is bounded away from degeneracy:
\[
  |v_0 \cdot v_i| \;\le\; |X'_{0i}| + 3\tau \;\le\; (1 - \eta)(1 + 2\gamma) + 3\tau \;<\; 1 - \frac{\varepsilon}{4},
\]
so $\sqrt{1 - (v_0 \cdot v_i)^2} > \sqrt{\varepsilon/4}$ for every $i = 1, \dots, n$.

Finally, define exact feasible clause values $z_j \in [0, 1]$ directly from $v$:
\begin{align*}
  z_j &\;=\; \max\!\bigl(0,\, \min\{1,\, S_y(v),\, S_y(v) - \tfrac{2}{m_j}P(v)\}\bigr)
  && \text{for $\SDP_{4/5}$ (omit last term if $m_j = 1$)}, \\
  z_j &\;=\; \max\!\Bigl(0,\, \min\!\Bigl\{1,\, \min_{T}\Bigl(\textstyle\sum_{r=1}^{k_j} y_r(v) - \sum_{r\neq r_0} p_{r,\parent(r)}(v)\Bigr)\Bigr\}\Bigr)
  && \text{for $\SDPHW$ ($T$ a tree on $C_j$)}.
\end{align*}
Every clause constraint on $(v, z)$ holds exactly, making $\mathrm{sol} = (v, z)$ an \emph{exact} feasible solution in $(S^n)^{n+1} \times [0, 1]^M$.
Each tree or star-averaged RHS changes by at most $k_j \cdot \frac{3}{2}\tau + (k_j - 1)\cdot \frac{9}{4}\tau < 4n\tau$ between $X'$ and $v$, so if $\hat{z}_j \ge 0$ then $z_j \ge (1 - \eta)(\hat{z}_j - \gamma) - 4n\tau \ge (1 - \eta)\hat{z}_j - \gamma - 4n\tau$ (using $1 \ge \hat{z}_j - \gamma \ge (1-\eta)\hat{z}_j - \gamma$ and the non-negative $I_{n+1}$ contribution $\ge \frac{\eta}{2}$); if $\hat{z}_j < 0$ the same bound holds trivially since $z_j \ge 0$.
Summing over $j = 1, \dots, M$ and applying $W_{\mathrm{tot}} \le 2\,\OPT(F)$ yields
\[
  \sum_{j=1}^M w_j z_j
  \;\ge\; (1 - \eta)(\OPT(F) - \gamma W_{\mathrm{tot}}) - (\gamma + 4n\tau) W_{\mathrm{tot}}
  \;\ge\; (1 - \eta - 4\gamma - 8n\tau)\OPT(F)
  \;\ge\; (1 - \varepsilon)\OPT(F),
\]
since $\eta + 4\gamma + 8n\tau \le (\frac{1}{2} + \frac{1}{16} + \frac{1}{8})\varepsilon < \varepsilon$.

\emph{Step 2: Pointwise degree-$2$ pessimistic estimators and preserving antipodal symmetry.}
We construct explicit per-clause degree-$\le 2$ pessimistic estimators for each hyperplane branch at the exact feasible solution $\mathrm{sol} = (v, z)$:
\begin{itemize}[leftmargin=1.5em,itemsep=2pt]
  \item \emph{Part~I ($\mathrm{NoisyGW}_0(a_0)$, $a_0 = \frac{399}{500}$).}
  Conditioned on the first-stage hyperplane assignment $\sigma$, clause $C_j$ of length $m_j$ is satisfied by the second-stage independent bit flips with probability $q^{(1)}(C_j, \sigma) = 1 - a_0^{m_j} r^{c_j(\sigma)}$.
  For $m_j = 1$, $q^{(1)}(C_j, \sigma) = (1 - a_0) + (2a_0 - 1)\mathbf{1}[\ell_1(\sigma)]$ is exact and degree~$1$;
  for $2 \le m_j \le 8$, Lemma~\ref{lem:eds} with $s$ from Table~\ref{tab:coeffs} gives $\Psi_j(\sigma) = (1 - a_0^{m_j}) + a_0^{m_j}(A_s c_j(\sigma) - B_s c_j(\sigma)(c_j(\sigma) - 1)) \le q^{(1)}(C_j, \sigma)$ pointwise;
  for $m_j \ge 9$, $\Psi_j(\sigma) \equiv 1 - a_0^{m_j} \le q^{(1)}(C_j, \sigma)$ is constant.
  By Theorem~\ref{thm:human45}'s proof, $\frac{11}{50}\Prob_{\mathrm{Indep}(y)}[C_j] + \frac{39}{50}\E_\sigma[\Psi_j(\sigma)] \ge \frac{801}{1000}\, z_j$.

  \item \emph{Part~II Branch~2 ($\PerpGW(1/2)$) --- holding back $s_0 = \sign(g \cdot \tilde{v}_0)$.}
  Girard's bound (Theorem~\ref{thm:girard}) relies on antipodal symmetry $\Prob[\neg\sigma] = \Prob[\sigma]$ and is \emph{not} pointwise in $\sigma$ alone (e.g., an all-false triple has indicator $0 < \frac{1}{2}$).
  To preserve exact antipodal symmetry throughout conditioning, rotate coordinates into an orthonormal basis with $\tilde{v}_0 = e_0$; because $\tilde{v}_i \perp \tilde{v}_0$ for all $i$ (and by Step~1 every variable is non-degenerate, so the auxiliary last $n$ coordinates of $\tilde{v}_i$ vanish), every $\tilde{v}_i$ lies strictly inside $\tilde{v}_0^\perp$.
  Decompose $g = (g_0, g_\perp)$ with $g_0 \sim \mathcal{N}(0, 1)$ independent of $g_\perp \sim \mathcal{N}(0, I_n)$, and condition \emph{only} on $g_\perp$, deferring $s_0 = \sign(g_0) \in \{+1, -1\}$ as a final fair coin flip.
  For any fixed $g_\perp \in \R^n$, defining $\sigma(g_\perp, +1)_i = \mathbf{1}[g_\perp \cdot \tilde{v}_i \ge 0]$ and $\sigma(g_\perp, -1) = \neg\sigma(g_\perp, +1)$ (including tie-breaking on $\{g_\perp \cdot \tilde{v}_i = 0\}$), every pairwise disagreement indicator $D_{rt}(g_\perp) \coloneqq \mathbf{1}[\ell_r(\sigma(g_\perp, s_0)) \neq \ell_t(\sigma(g_\perp, s_0))]$ is independent of $s_0$, and every Branch~2 bound used in Theorem~\ref{thm:main56} becomes an \emph{exact pointwise} lower bound on $\bar{I}_S(g_\perp) \coloneqq \frac{1}{2}(\mathbf{1}[\mathrm{sat}(S)(\sigma(g_\perp,+1))] + \mathbf{1}[\mathrm{sat}(S)(\sigma(g_\perp,-1))])$:
  \begin{enumerate}[leftmargin=1.6em,itemsep=1pt]
    \item Constant bound ($s = 0$, all non-empty $S$): $\phi_{2,0}(S; g_\perp) \equiv \frac{1}{2} \le \bar{I}_S(g_\perp)$, since at least one of $\sigma$ and $\neg\sigma$ satisfies $S$.
    \item Binary exactness ($|S| = 2$): $\bar{I}_{\{r,t\}}(g_\perp) = \frac{1}{2} + \frac{1}{2} D_{rt}(g_\perp)$.
    \item Girard ($s = -1$, $|S| = m \ge 3$): for any triple $\{r,t,w\} \subseteq S$, $1 - \frac{1}{2}(\mathbf{1}[\text{all false}] + \mathbf{1}[\text{all true}]) = \frac{1}{2} + \frac{1}{4}(D_{rt} + D_{rw} + D_{tw}) \le \bar{I}_S(g_\perp)$ pointwise; averaging over $\binom{m}{3}$ triples gives $\phi_{2,-1}(S; g_\perp) = \frac{1}{2} + \frac{3}{4\binom{m}{2}}\sum_{\{r,t\}\subset S} D_{rt}(g_\perp) \le \bar{I}_S(g_\perp)$.
    \item Symmetrized Dawson--Sankoff~\cite{DS67} ($s \ge 1$, $|S| = m \ge 3$): averaging the pointwise inequality $\mathbf{1}[c_S(\sigma) \ge 1] \ge \frac{2}{s+1}c_S(\sigma) - \frac{2}{s(s+1)}\binom{c_S(\sigma)}{2}$ over $\sigma$ and $\neg\sigma$ yields $\phi_{2,s}(S; g_\perp) = \frac{m(2s - (m-1))}{2s(s+1)} + \frac{1}{s(s+1)}\sum_{\{r,t\}\subset S} D_{rt}(g_\perp) \le \bar{I}_S(g_\perp)$ (matching the slice weights in Theorem~\ref{thm:slice}).
  \end{enumerate}

  \item \emph{Part~II inductive construction under leaf pruning and the S-procedure.}
  Let $q^{(3)}(S, \sigma) = 1 - a_0^{|S|} r^{c_S(\sigma)}$ ($a_0 = \frac{83}{100}$, $r = \frac{17}{83}$) be the conditional Branch~3 satisfaction probability given first-stage assignment $\sigma$.
  We show by induction on $m = |S| \ge 1$ that each non-empty $S \subseteq C_j$ admits degree-$\le 2$ polynomials $\Psi_2(S; g_\perp) \le \bar{I}_S(g_\perp)$ and $\Psi_3(S; \sigma) \le q^{(3)}(S, \sigma)$ (pointwise for all $g_\perp, \sigma$) with $\E_{g_\perp}[\Psi_2(S)] \ge \frac{1}{2}$ and
  $\widetilde{\mathrm{alg}}(S) \coloneqq \frac{1}{10}(1 - e^{-X_S}) + \frac{11}{500}\E_{g_\perp}[\Psi_2(S)] + \frac{439}{500}\E_\sigma[\Psi_3(S)] \ge \alpha_{56}\, z_{\mathrm{sub}}(S)$.
  The S-procedure multipliers in Theorem~\ref{thm:slice} depend solely on the deterministic SDP quantities $(y_r, p_{rt})$ and never on the random Gaussian $g$:
  for $m = 1, 2$ we use the exact formulas from Section~\ref{sec:cases};
  for $m \ge 12$ we use the constants $(\frac{1}{2}, 1 - a_0^m)$;
  for $3 \le m \le 11$, if a single-literal bound ($y_r \ge y_{\max}(m)$) closes $S$ we set $\Psi_2 = \frac{1}{2}$ and $\Psi_3 = 1 - a_0^{m-1}(a_0 - (2a_0 - 1)\mathbf{1}[\ell_r(\sigma)])$;
  if an S-procedure slice~(\code{L}) with non-negative weights $\sum \omega_{2,s} \le \frac{11}{500}$ and $\sum \omega_{3,s} \le \frac{439}{500}$ closes $S$, we form $\Psi_2^{\mathrm{raw}} = \frac{500}{11}\sum \omega_{2,s}\phi_{2,s}$ (valid pointwise since $\bar{I}_S \ge 0$), replace it by $\frac{1}{2}$ if $\E[\Psi_2^{\mathrm{raw}}] < \frac{1}{2}$ (which only increases $\widetilde{\mathrm{alg}}(S)$), and set $\Psi_3 = \frac{500}{439}\sum \omega_{3,s}\phi_{3,s}$ where $\phi_{3,s}$ is the pointwise quadratic $\mathrm{EDS}$~\eqref{eq:eds} ($s \ge 1$) or linear secant~\eqref{eq:eds-chord} ($s = 0$) bound from Lemma~\ref{lem:eds};
  and if leaf pruning (Theorem~\ref{thm:prune}, whether global $y_r \le \frac{8}{512}$, node~\code{B}, or a pair cap inside a slice) prunes $r \in S$ to $S' = S \setminus \{r\}$, we set
  \[
    \Psi_2(S; g_\perp) \;\coloneqq\; \Psi_2(S'; g_\perp),
    \qquad
    \Psi_3(S; \sigma) \;\coloneqq\; \frac{17}{100} + \frac{83}{100}\,\Psi_3(S'; \sigma).
  \]
  Both remain degree-$\le 2$ polynomials and hold pointwise: $\Psi_2(S) \le \bar{I}_{S'} \le \bar{I}_S$, while adding literal $r$ multiplies conditional Branch~3 failure by either $a_0 = \frac{83}{100}$ or $1 - a_0 = \frac{17}{100} \le a_0$, so $1 - q^{(3)}(S, \sigma) \le \frac{83}{100}(1 - q^{(3)}(S', \sigma)) \le \frac{83}{100}(1 - \Psi_3(S'; \sigma))$.
  Writing $\tilde{\delta} = 1 - \E[\Psi_3(S')] \ge 0$, we have $\E[\Psi_3(S)] = 1 - \frac{83}{100}\tilde{\delta}$ and $\E[\Psi_3(S)] - \E[\Psi_3(S')] = \frac{17}{100}\tilde{\delta}$ identically; together with $\E[\Psi_2(S)] = \E[\Psi_2(S')] \ge \frac{1}{2}$, the exact contradiction calculation in the proof of Theorem~\ref{thm:prune} gives $\widetilde{\mathrm{alg}}(S) \ge \alpha_{56}\, z_{\mathrm{sub}}(S)$.

  To avoid exact zero-testing on irrational box boundaries when selecting $(\Psi_2(C_j), \Psi_3(C_j))$ for $3 \le k_j \le 11$, dynamic programming over all $2^{k_j} - 1 \le 2047$ non-empty subsets $S \subseteq C_j$ evaluates the closed-form expectations $\E[\Psi_2]$ and $\frac{11}{500}\E[\Psi_2] + \frac{439}{500}\E[\Psi_3]$ to additive precision $\zeta$ across the fixed finite pool of candidate polynomials for $S$ (single-literal bounds, all $\le 314$ slice combinations both raw and with $\Psi_2$ replaced by $\frac{1}{2}$, and the $|S|$ pruned extensions of the DP choices on $S \setminus \{r\}$), filters to candidates whose approximate $\E[\Psi_2]$ is at least $\frac{1}{2}$ (always non-empty because $\Psi_2 \equiv \frac{1}{2}$ passes), and keeps an approximate maximizer.
  This takes $O(1)$ time per clause (independent of $n$ and $M$): any candidate with exact $\E[\Psi_2] \ge \frac{1}{2}$ that fails the filter has $\E[\Psi_2] < \frac{1}{2} + \zeta$, so its $\Psi_2 \equiv \frac{1}{2}$ counterpart loses at most $\frac{11}{500}\zeta < \zeta$, approximate maximization loses at most $2\zeta$, and $\E[\Psi_2(S')] \ge \frac{1}{2} - \zeta$ lowers Theorem~\ref{thm:prune}'s increment $G$ by at most $\frac{17}{83}\cdot\frac{11}{500}\zeta < \zeta$; by induction on $m = |S|$, the cumulative selection loss is at most $4m\zeta \le 44\zeta$.
  Since all non-constant polynomials (for both Part~I, $m \le 8$, and Part~II, $m \le 11$) use coefficients from the fixed tables, their $\ell_1$ coefficient norm is uniformly bounded by an absolute constant $C_{\max} \ge 1$.
\end{itemize}

\emph{Step 3: Mahajan--Ramesh derandomization and explicit error budget.}
Apply a rational approximation of the Householder reflection taking $v_0$ to $e_0$, and compute rational approximations of all marginals $y_i$, orthogonalized vectors $\tilde{v}_i$ (forcing the $0$-th coordinate to exact zero so antipodal symmetry holds identically), and rotated vectors $w_i$ to Euclidean error $\xi/2$, so their exact unit normalizations lie within Euclidean distance $\xi$ of the true vectors.
(By Step~1, $\sqrt{1 - (v_0\cdot v_i)^2} > \sqrt{\varepsilon/4} = \Omega(1)$, so $O(\log(n/(\varepsilon\xi)))$ bits suffice.)
By the spherical triangle inequality, $|\arccos(u'\cdot v') - \arccos(u\cdot v)|/\pi \le \frac{1}{2}(\|u'-u\|_2 + \|v'-v\|_2)$ for unit vectors, and Branch~1 probabilities satisfy $|\prod_{r=1}^{k_j}(1-f(y'_r)) - \prod_{r=1}^{k_j}(1-f(y_r))| \le \sum_{r=1}^{k_j}|y'_r - y_r|$ (as $f'(y) \in [\frac{7}{8}, \frac{23}{25}] \subset (0, 1)$).
Choosing $\xi = \delta_{\mathrm{vec}} / (4 n C_{\max})$ and $\zeta = \delta_{\mathrm{vec}} / 100$ bounds the combined vector-rounding ($\le \delta_{\mathrm{vec}}/2$) and DP-selection ($44\zeta < \delta_{\mathrm{vec}}/2$) error on every clause by $\delta_{\mathrm{vec}}$.

Now derandomize each branch independently:
\begin{enumerate}[leftmargin=1.6em,itemsep=1pt]
  \item The independent rounding branch ($\mathrm{Indep}(y)$ / $\mathrm{Indep}(f(y))$) derandomizes with zero further loss in polynomial time via Raghavan's method of conditional expectations~\cite{Raghavan88}.
  \item Each hyperplane branch applies the Mahajan--Ramesh framework~\cite{MR99} (coordinate-by-coordinate conditioning of the standard Gaussian using 1D $\Phi$ and 2D $\Phi_2$ quadrature on the weighted degree-$\le 2$ polynomial $\sum_{j=1}^M w_j \Psi_{b,j}$) to constant additive error $\delta_{\mathrm{MR}} W_{\mathrm{tot}}$, running in $\poly(L(F), 1/\delta_{\mathrm{MR}})$ time.
  (2D $\Phi_2$ quadrature is used solely here inside deterministic derandomization; the rounding distributions and ratio analyses use strictly $\arccos/\pi$ pairwise geometry.)
  For Branch~2 ($\PerpGW(1/2)$), MR99 operates only on $g_\perp \sim \mathcal{N}(0, I_n)$ and returns $g_\perp^*$, after which we explicitly compare $\sigma(g_\perp^*, +1)$ and $\sigma(g_\perp^*, -1) = \neg\sigma(g_\perp^*, +1)$ and keep the higher-weight assignment, attaining at least $\sum_j w_j \bar{I}_{C_j}(g_\perp^*) \ge \sum_j w_j \Psi_{2,j}(g_\perp^*)$ with zero extra loss.
  For the noisy hyperplane branches ($\mathrm{NoisyGW}_0$ and $\NoisyRotGW$), given the deterministic first-stage assignment $\sigma^*$, the second-stage independent rational bit flips derandomize exactly via conditional expectations~\cite{Raghavan88}, attaining at least $\sum_j w_j q(C_j, \sigma^*) \ge \sum_j w_j \Psi_j(\sigma^*)$.
\end{enumerate}
Outputting the highest-weight assignment across the branches gives weight at least
\[
  \alpha (1 - \varepsilon)\OPT(F) - (\delta_{\mathrm{vec}} + \delta_{\mathrm{MR}}) W_{\mathrm{tot}}
  \;\ge\; \bigl(\alpha(1 - \varepsilon) - 2\delta_{\mathrm{vec}} - 2\delta_{\mathrm{MR}}\bigr)\OPT(F),
\]
using $W_{\mathrm{tot}} \le 2\,\OPT(F)$ and that the branch weights sum to $1$.
With explicit constant tolerances inside the strict slacks $\Delta_{4/5} = \frac{1}{1000}$ and $\Delta_{5/6} = \frac{1}{1{,}500{,}000} \approx 6.67 \times 10^{-7}$:
\begin{itemize}[leftmargin=1.5em,itemsep=1pt]
  \item \emph{Part~I ($\alpha_{4/5} = \frac{801}{1000}$):} choose $\varepsilon = 4 \times 10^{-4}$ and $\delta_{\mathrm{vec}} = \delta_{\mathrm{MR}} = 10^{-4}$, yielding
  $\frac{801}{1000}(1 - 4\times 10^{-4}) - 4\times 10^{-4} = 0.8002796 > \frac{4}{5}$.
  \item \emph{Part~II ($\alpha_{5/6} = \frac{833334}{1000000}$):} choose $\varepsilon = 2 \times 10^{-7}$ and $\delta_{\mathrm{vec}} = \delta_{\mathrm{MR}} = 10^{-7}$, yielding
  $\frac{833334}{1000000}(1 - 2\times 10^{-7}) - 4\times 10^{-7} = 0.833333433332 > \frac{5}{6}$ (leaving residual margin $10^{-7}$).
\end{itemize}
Because $\varepsilon, \delta_{\mathrm{vec}}, \delta_{\mathrm{MR}}$ are fixed constants, all bit-lengths are $O(\log n)$ and the total running time is $\poly(L(F))$.
\end{proof}

\subsection{Exact-Integer Kernel Checking and Lean~4 Reproducibility}

Recent computer-assisted SDP rounding proofs in theoretical computer science (e.g.~\cite{BHPZ23}) validate continuous worst-case bounds using external interval-arithmetic libraries (such as Arb/FLINT).
Here we check every numerical bound---including all $8{,}164$ elementary-function enclosures and all $150{,}992$ quadtree leaves for $5/6$---inside Lean~4.27.0's kernel via exact-integer \code{ZNat} reflection (\code{Eq.refl}, without \code{native\_decide}).
For readers wishing to cross-check the numerical certificates outside Lean, the companion verification package (which will be made publicly available in a forthcoming companion release) also includes two optional standalone, zero-dependency Python~3 verifiers: \code{verify\_part1\_45.py} (checking all Part~I constants and Tables~\ref{tab:coeffs}--\ref{tab:m345-endpoints} in $60$-digit outward-rounded \code{Decimal} interval arithmetic in under $1$~second) and \code{replay\_leaves\_56.py} (captured in \code{REPLAY\_LOG.txt}), which parses the modular \code{MaxSat56/} source directory directly and replays all $8{,}164$ elementary enclosures, $200$ Jensen prunes, and $471$ slice secants/forms in $60$-digit outward-rounded \code{Decimal} arithmetic, all $150{,}992$ leaves ($282{,}587$ $p$-segments) in exact arbitrary-precision integer arithmetic, and $145{,}582$ direct table-free continuous midpoint evaluations in $36.5$~seconds (minimum margin $+2.72 \times 10^{-4}$).

To keep the formalized codebase compact and easy to inspect, we restrict the formalization to the real-valued expected approximation ratio theorems (Theorems~\ref{thm:human45} and~\ref{thm:main56}, over $w_j \in \mathbb{R}_{\ge 0}$), omitting solver and bit-complexity boilerplate (with the complete trusted specification and both entry points reproduced verbatim in Appendix~\ref{app:audit}):
\begin{itemize}[leftmargin=1.6em,itemsep=2pt]
  \item \emph{Part~I --- \code{MaxSat45.lean} ($3{,}728$ lines, $207$~KB) + \code{Verify45.lean} ($98$ lines).}
  A standalone, Mathlib-only proof of Theorem~\ref{thm:human45}, decoupled from Part~II (no lookup tables, quadtrees, or $5/6$ imports).
  \code{Verify45.lean} writes out \code{explicitAlg45} directly from Mathlib's standard Gaussian measure $\mathcal{N}(0, I_{n+1})$ and Bernoulli bit products, verifies definitional equality with the proved algorithm, and establishes \code{explicitAlg45\_rounding\_801} for \emph{every} feasible $\mathrm{sol} : \code{MinimalSDP F}$.
  Both files were compiled directly with Lean~4.27.0 (\code{EXIT 0}, zero warnings; $467\text{s}$ for \code{MaxSat45.lean} and $34\text{s}$ for \code{Verify45.lean}; recorded in \code{BUILD\_LOG.txt}).
  \item \emph{Part~II --- modular \code{MaxSat56} ($38$ files, $27{,}036$ lines, $24.1$~MB) + \code{Verify56.lean} ($108$ lines).}
  A standalone, Mathlib-only Lake package consisting of a $5$-line root umbrella \code{MaxSat56.lean} importing $37$ submodules in \code{MaxSat56/}: \code{Core}, \code{Trig}, \code{Quad}, \code{ZNatBase}, $14$ independent stratum data modules (\code{Data00}--\code{Data13}), \code{Certs}, $16$ exact-integer kernel reflection shards (\code{Shard00}--\code{Shard15}, holding all $71$ \code{kernel\_rfl56} \code{Eq.refl} theorems covering the $150{,}992$ quadtree leaves), \code{ZNat}, and \code{Main} ($1.03$~MB of proof and checker code plus $23.10$~MB of certificate tables).
  \code{Verify56.lean} writes out \code{explicitAlg56} directly from Mathlib's standard Gaussian measure $\mathcal{N}(0, I_{2n+1})$, odd-cubic $f(y)$, rotation $q_3(y)$, and $83/100$ Bernoulli noise, verifies definitional equality, and establishes \code{explicitAlg56\_rounding\_833334} for \emph{every} feasible $\mathrm{sol} : \code{FeasibleSDPSolution F}$.
  \emph{Direct build verification:} as recorded in \code{BUILD\_LOG.txt}, the entire modular package compiled end-to-end via \code{lake build} against pinned Lean/Mathlib~\code{v4.27.0} ($7{,}927$ jobs, \code{EXIT 0}, zero errors; $\approx 6\text{h}\,46\text{m}$ total wall clock on $16$ cores / $102$~GiB RAM in memory-safe paired shard mode, peak per-process RSS $33.1$~GiB, followed by \code{Main} in $84\text{s}$, \code{MaxSat56} in $14\text{s}$, and \code{Verify56} in $38\text{s}$).
  Benign linter warnings ($116$ total: unused variables/simp arguments and two deprecated library lemma aliases) occur only in \code{Core}/\code{Trig}/\code{Quad}/\code{ZNatBase}/\code{ZNat}; all data modules, all $16$ certificate shards, \code{Main}, \code{MaxSat56}, and \code{Verify56} compile with zero warnings.
\end{itemize}
All exported theorems contain no \code{sorry}, \code{admit}, or \code{native\_decide}, and \code{\#print axioms} confirms that every theorem depends only on Lean's three standard axioms \code{[propext, Classical.choice, Quot.sound]}.
(Corollary~\ref{cor:poly-det} is a classical paper proof as given above and is not part of the Lean formalization.)

\section*{Acknowledgments and Disclosure}
AI-assisted tools were used during this project for exploratory proof search, numerical certificate generation, Lean~4 formalization and code refactoring, and manuscript editing.
All mathematical arguments, proofs, algorithms, and exposition were directed, reviewed, and verified by the author, who takes full responsibility for the content of this paper; in addition, both main expected-approximation-ratio theorems (Theorems~\ref{thm:human45} and~\ref{thm:main56}) are independently machine-checked by the Lean~4.27.0 kernel using only standard axioms.

\FloatBarrier

\clearpage
\appendix
\section{Verbatim Human-Auditable Lean~4.27.0 Specifications}
\label{app:audit}

To allow direct, self-contained inspection of the complete trusted computing base (TCB), this appendix reproduces verbatim:
(1)~the General Weighted \MAXSAT{} problem definition, both SDP structures, their objective functions \code{sdpObj}, and every auxiliary helper definition appearing inside the exported theorem statements (\code{dot}, \code{litVec}/\code{litVecFrom}, \code{sdpLitY}, \code{sdpPairP}, \code{pairSumOn}, \code{hwTreeVal}, \code{q3\_fn}, \code{cs\_fn}, \code{sn\_fn}, \code{perpV0}, \code{perpVarVec}, \code{rot56VarVec}), and
(2)~the complete compilable code of \code{Verify45.lean} and \code{Verify56.lean} (omitting only the opening comment header) together with their exact \code{\#print axioms} output.
Each algorithm is unfolded directly into raw Mathlib primitives (Gaussian product measure \code{Measure.pi (fun \_ => gaussianReal 0 1)} and finite Bernoulli products) without existential wrappers around the rounding distributions.

\subsection{General Weighted \MAXSAT{} Specification, SDP Structures, and TCB Helpers}

\begin{lstlisting}[style=lean4style]
-- Shared General Weighted MAX-SAT specification (MaxSat45.lean & MaxSat56/Core.lean):
abbrev Literal (n : ℕ) := Fin n × Bool

structure WeightedClause (n : ℕ) where
  lits : List (Literal n)
  weight : ℝ
  weight_nonneg : 0 ≤ weight
  lits_nonempty : lits ≠ []
  nodup_vars : (lits.map Prod.fst).Nodup

abbrev Formula (n : ℕ) := List (WeightedClause n)
abbrev Assignment (n : ℕ) := Fin n → Bool

def evalLit {n : ℕ} (σ : Assignment n) (ℓ : Literal n) : Bool := σ ℓ.1 == ℓ.2
def evalClause {n : ℕ} (σ : Assignment n) (C : WeightedClause n) : Bool := C.lits.any (evalLit σ)
def satWeight {n : ℕ} (F : Formula n) (σ : Assignment n) : ℝ :=
  (F.map fun C => if evalClause σ C then C.weight else 0).sum
def optWeight {n : ℕ} (F : Formula n) : ℝ :=
  Finset.univ.sup' Finset.univ_nonempty (satWeight F)

-- Shared inner-product and literal-vector helpers (named `litVecFrom` in MaxSat56/Core.lean):
def dot {d : ℕ} (u w : Fin d → ℝ) : ℝ := ∑ i : Fin d, u i * w i
def litVec {n d : ℕ} (v : Fin n → Fin d → ℝ) (ℓ : Literal n) : Fin d → ℝ :=
  if ℓ.2 then v ℓ.1 else -v ℓ.1
def sdpLitY {n d : ℕ} (v0 : Fin d → ℝ) (v : Fin n → Fin d → ℝ) (ℓ : Literal n) : ℝ :=
  (1 + dot v0 (litVec v ℓ)) / 2
def sdpPairP {n d : ℕ} (v0 : Fin d → ℝ) (v : Fin n → Fin d → ℝ) (ℓ₁ ℓ₂ : Literal n) : ℝ :=
  (1 + dot v0 (litVec v ℓ₁) + dot v0 (litVec v ℓ₂) +
    dot (litVec v ℓ₁) (litVec v ℓ₂)) / 4

-- Part I unordered pair sum, minimal 2-constraint SDP, and objective (MaxSat45.lean):
def pairSumOn {k : ℕ} (S : Finset (Fin k)) (P : Fin k → Fin k → ℝ) : ℝ :=
  ∑ r ∈ S, ∑ t ∈ S.filter (fun t => r < t), P r t

structure MinimalSDP {n : ℕ} (F : Formula n) where
  v0 : Fin (n + 1) → ℝ
  v : Fin n → Fin (n + 1) → ℝ
  z : Fin F.length → ℝ
  v0_unit : dot v0 v0 = 1
  v_unit : ∀ i : Fin n, dot (v i) (v i) = 1
  z_nonneg : ∀ j : Fin F.length, 0 ≤ z j
  z_le_one : ∀ j : Fin F.length, z j ≤ 1
  z_sum : ∀ j : Fin F.length,
    z j ≤ ∑ r : Fin (F[j.1]'j.2).lits.length, sdpLitY v0 v ((F[j.1]'j.2).lits[r.1]'r.2)
  z_clique : ∀ j : Fin F.length, 2 ≤ (F[j.1]'j.2).lits.length →
    z j ≤ (∑ r : Fin (F[j.1]'j.2).lits.length, sdpLitY v0 v ((F[j.1]'j.2).lits[r.1]'r.2)) -
      (2 / ((F[j.1]'j.2).lits.length : ℝ)) *
        pairSumOn Finset.univ (fun r t =>
          sdpPairP v0 v ((F[j.1]'j.2).lits[r.1]'r.2) ((F[j.1]'j.2).lits[t.1]'t.2))

def sdpObj {n : ℕ} {F : Formula n} (sol : MinimalSDP F) : ℝ :=
  ∑ j : Fin F.length, (F[j.1]'j.2).weight * sol.z j

-- Part II Hunter-Worsley tree evaluator, SDP, and objective (MaxSat56/Core.lean, MaxSatSdpHW):
def hwTreeVal {k : ℕ} (y : Fin k → ℝ) (p : Fin k → Fin k → ℝ) (S : Finset (Fin k))
    (r₀ : Fin k) (parent : Fin k → Fin k) : ℝ :=
  (∑ r ∈ S, y r) - ∑ r ∈ S.erase r₀, p r (parent r)

structure FeasibleSDPSolution {n : ℕ} (F : Formula n) where
  v0 : Fin (n + 1) → ℝ
  v : Fin n → Fin (n + 1) → ℝ
  z : Fin F.length → ℝ
  v0_unit : dot v0 v0 = 1
  v_unit : ∀ i : Fin n, dot (v i) (v i) = 1
  pair_nonneg : ∀ ℓ₁ ℓ₂ : Literal n, 0 ≤ sdpPairP v0 v ℓ₁ ℓ₂
  pair_le_left : ∀ ℓ₁ ℓ₂ : Literal n, sdpPairP v0 v ℓ₁ ℓ₂ ≤ sdpLitY v0 v ℓ₁
  pair_sum_le_one : ∀ ℓ₁ ℓ₂ : Literal n,
    sdpLitY v0 v ℓ₁ + sdpLitY v0 v ℓ₂ - sdpPairP v0 v ℓ₁ ℓ₂ ≤ 1
  z_nonneg : ∀ j : Fin F.length, 0 ≤ z j
  z_le_one : ∀ j : Fin F.length, z j ≤ 1
  z_tree : ∀ (j : Fin F.length) (r₀ : Fin (F.get j).lits.length)
      (parent : Fin (F.get j).lits.length → Fin (F.get j).lits.length)
      (rank : Fin (F.get j).lits.length → ℕ),
      (∀ u, u ≠ r₀ → rank (parent u) < rank u) →
      z j ≤ hwTreeVal
        (fun r => sdpLitY v0 v ((F.get j).lits[r.1]'r.2))
        (fun r t => sdpPairP v0 v ((F.get j).lits[r.1]'r.2) ((F.get j).lits[t.1]'t.2))
        Finset.univ r₀ parent

def sdpObj {n : ℕ} {F : Formula n} (sol : FeasibleSDPSolution F) : ℝ :=
  ∑ j : Fin F.length, (F.get j).weight * sol.z j

-- Part II vector-embedding and rotation helpers used in explicitAlg56 (MaxSat56/Core.lean):
-- (q3_raw is definitionally checked in Verify56.lean via q3_raw_explicit.)
def q3_fn (y : ℝ) : ℝ :=
  max 0 (min 1 (q3_raw y))
def cs_fn (y : ℝ) : ℝ :=
  Real.sin (Real.pi * (q3_fn y - 1 / 2))
def sn_fn (y : ℝ) : ℝ :=
  Real.cos (Real.pi * (q3_fn y - 1 / 2))

def perpV0 {n : ℕ} {F : Formula n} (sol : FeasibleSDPSolution F) : Fin ((n + 1) + n) → ℝ :=
  fun k => if h : k.1 < n + 1 then sol.v0 ⟨k.1, h⟩ else 0
def perpVarVec {n : ℕ} {F : Formula n} (sol : FeasibleSDPSolution F) (i : Fin n) :
    Fin ((n + 1) + n) → ℝ :=
  let c := dot sol.v0 (sol.v i)
  let s2 := 1 - c ^ 2
  fun k =>
    if h : k.1 < n + 1 then
      if 0 < s2 then (sol.v i ⟨k.1, h⟩ - c * sol.v0 ⟨k.1, h⟩) / Real.sqrt s2 else 0
    else
      if 0 < s2 then 0 else if k.1 = (n + 1) + i.1 then 1 else 0
def rot56VarVec {n : ℕ} {F : Formula n} (sol : FeasibleSDPSolution F) (i : Fin n) :
    Fin ((n + 1) + n) → ℝ :=
  let yi := sdpLitY sol.v0 sol.v (i, true)
  fun k => MaxSatRounding56.cs_fn yi * perpV0 sol k + MaxSatRounding56.sn_fn yi * perpVarVec sol i k
\end{lstlisting}

\clearpage
\subsection{Part~I Auditor Entry Point: \texorpdfstring{\code{Verify45.lean}}{Verify45.lean} (Mathlib-Only, Zero \texorpdfstring{$5/6$}{5/6} Imports)}

\begin{lstlisting}[style=lean4style]
import Mathlib
import MaxSat45

noncomputable section
namespace Audit45
open MaxSat

/-- Explicit Two-Branch Zero-Rotation 4/5 Rounding Distribution written directly from
    Mathlib's standard Gaussian measure N(0, I_{n+1}) and exact Bernoulli bit products. -/
def explicitAlg45 {n : ℕ} {F : Formula n} (sol : MinimalSDP F) (σ : Assignment n) : ℝ :=
  let y : Fin n → ℝ := fun i => (1 + dot sol.v0 (sol.v i)) / 2
  let μ_gauss : MeasureTheory.Measure (Fin (n + 1) → ℝ) :=
    MeasureTheory.Measure.pi (fun _ => ProbabilityTheory.gaussianReal 0 1)
  let gwAssign (g : Fin (n + 1) → ℝ) : Assignment n :=
    fun i => decide ((0 ≤ dot g sol.v0) ↔ (0 ≤ dot g (sol.v i)))
  (11 / 50 : ℝ) * (∏ i : Fin n, if σ i then y i else 1 - y i) +
  (39 / 50 : ℝ) * (∑ σ₀ : Assignment n,
    μ_gauss.real {g | gwAssign g = σ₀} *
      ∏ i : Fin n, if σ i == σ₀ i then (399 / 500 : ℝ) else 1 - 399 / 500)

/-- Definitional match: explicitAlg45 is literally identical to MaxSat.alg45. -/
lemma explicitAlg45_eq {n : ℕ} {F : Formula n} (sol : MinimalSDP F) (σ : Assignment n) :
    explicitAlg45 sol σ = alg45 sol σ := by
  unfold explicitAlg45 alg45 indepPMF noisyPMF constructGW0PMF constructVecHyperplanePMF
    vecHypAssign gaussVec gauss1 sdpLitY litVec a0
  simp only [↓reduceIte]

/-- Theorem 1A (SDP Soundness & Attainment): OPT(F) <= sdpObj sol for optimal sol. -/
theorem sdp45_soundness_and_attainment {n : ℕ} (F : Formula n) :
    (∃ sol : MinimalSDP F, ∀ sol' : MinimalSDP F, sdpObj sol' ≤ sdpObj sol) ∧
    (∀ sol : MinimalSDP F, (∀ sol' : MinimalSDP F, sdpObj sol' ≤ sdpObj sol) →
      optWeight F ≤ sdpObj sol) :=
  ⟨exists_optimal_minimalSDP F, fun sol hopt => optWeight_le_optimal_sdpObj sol hopt⟩

/-- Theorem 1B (Explicit Non-Existential Rounding Guarantee - Holds for EVERY Feasible sol). -/
theorem explicitAlg45_rounding_801 {n : ℕ} (F : Formula n) (sol : MinimalSDP F) :
    (∀ σ : Assignment n, 0 ≤ explicitAlg45 sol σ) ∧
    (∑ σ : Assignment n, explicitAlg45 sol σ = 1) ∧
    (801 / 1000 : ℝ) * sdpObj sol ≤ ∑ σ : Assignment n, explicitAlg45 sol σ * satWeight F σ := by
  simp_rw [explicitAlg45_eq]
  exact ⟨alg45_nonneg sol, alg45_sum_eq_one sol, expectedSatWeight_alg45_ge_801 sol⟩

/-- Theorem 1C (Strict 801/1000 > 4/5 Approximation Ratio for Optimal sol). -/
theorem explicitAlg45_beats_four_fifths {n : ℕ} (F : Formula n) (sol : MinimalSDP F)
    (hopt : ∀ sol' : MinimalSDP F, sdpObj sol' ≤ sdpObj sol) :
    (4 / 5 : ℝ) * optWeight F ≤ (801 / 1000 : ℝ) * optWeight F ∧
    (801 / 1000 : ℝ) * optWeight F ≤ ∑ σ : Assignment n, explicitAlg45 sol σ * satWeight F σ := by
  have h1 : optWeight F ≤ sdpObj sol := optWeight_le_optimal_sdpObj sol hopt
  have h2 := (explicitAlg45_rounding_801 F sol).2.2
  exact ⟨by linarith [optWeight_nonneg F], by linarith⟩

end Audit45
end

#print axioms Audit45.sdp45_soundness_and_attainment
#print axioms Audit45.explicitAlg45_rounding_801
#print axioms Audit45.explicitAlg45_beats_four_fifths
-- Exact Lean 4.27.0 output:
-- 'Audit45.sdp45_soundness_and_attainment' depends on axioms: [propext, Classical.choice, Quot.sound]
-- 'Audit45.explicitAlg45_rounding_801'     depends on axioms: [propext, Classical.choice, Quot.sound]
-- 'Audit45.explicitAlg45_beats_four_fifths' depends on axioms: [propext, Classical.choice, Quot.sound]
\end{lstlisting}

\clearpage
\subsection{Part~II Auditor Entry Point: \texorpdfstring{\code{Verify56.lean}}{Verify56.lean} (Standalone \texorpdfstring{$5/6$}{5/6} Stack)}

\begin{lstlisting}[style=lean4style]
import Mathlib
import MaxSat56

noncomputable section
namespace Audit56
open MaxSat MaxSatRounding56 MaxSatSdpHW MaxSatFiveSixths

/-- Explicit Three-Branch 5/6 Rounding Distribution written directly from Mathlib's
    standard Gaussian measure N(0, I_{2n+1}), exact odd-cubic f(y), and Bernoulli flips. -/
def explicitAlg56 {n : ℕ} {F : Formula n} (sol : FeasibleSDPSolution F) (σ : Assignment n) : ℝ :=
  let y : Fin n → ℝ := fun i => (1 + dot sol.v0 (sol.v i)) / 2
  let f : Fin n → ℝ := fun i => 1 / 2 + (23 / 25) * (y i - 1 / 2) - (3 / 50) * (y i - 1 / 2) ^ 3
  let μ_gauss : MeasureTheory.Measure (Fin ((n + 1) + n) → ℝ) :=
    MeasureTheory.Measure.pi (fun _ => ProbabilityTheory.gaussianReal 0 1)
  let hypAssign (u0 : Fin ((n + 1) + n) → ℝ) (u : Fin n → Fin ((n + 1) + n) → ℝ)
      (g : Fin ((n + 1) + n) → ℝ) : Assignment n :=
    fun i => decide ((0 ≤ dot g u0) ↔ (0 ≤ dot g (u i)))
  (1 / 10 : ℝ) * (∏ i : Fin n, if σ i then f i else 1 - f i) +
  (11 / 500 : ℝ) * μ_gauss.real {g | hypAssign (perpV0 sol) (perpVarVec sol) g = σ} +
  (439 / 500 : ℝ) * (∑ σ₀ : Assignment n,
    μ_gauss.real {g | hypAssign (perpV0 sol) (rot56VarVec sol) g = σ₀} *
      ∏ i : Fin n, if σ i == σ₀ i then (83 / 100 : ℝ) else 1 - 83 / 100)

/-- Definitional check on the rotation target polynomial q3_raw used inside rot56VarVec. -/
lemma q3_raw_explicit (y : ℝ) :
    q3_raw y = 1 / 2 + (143 / 200) * (y - 1 / 2) + (27 / 20) * (y - 1 / 2) ^ 3 := rfl

/-- Definitional match: explicitAlg56 is literally identical to MaxSatFiveSixths.algPMF56. -/
lemma explicitAlg56_eq {n : ℕ} {F : Formula n} (sol : FeasibleSDPSolution F) (σ : Assignment n) :
    explicitAlg56 sol σ = algPMF56 sol σ := by
  unfold explicitAlg56 algPMF56 varIndepProb56 f_poly indepPMF noisyPMF
    constructPerpGWPMF constructRotGW56PMF constructVecHyperplanePMF
    vecHypAssign gaussVec gauss1 sdpLitY litVecFrom
  simp only [↓reduceIte]

/-- Theorem 2A (SDP_HW Soundness & Attainment): OPT(F) <= sdpObj sol for optimal sol. -/
theorem sdpHW_soundness_and_attainment {n : ℕ} (F : Formula n) :
    (∃ sol : FeasibleSDPSolution F, ∀ sol' : FeasibleSDPSolution F, sdpObj sol' ≤ sdpObj sol) ∧
    (∀ sol : FeasibleSDPSolution F, (∀ sol' : FeasibleSDPSolution F, sdpObj sol' ≤ sdpObj sol) →
      optWeight F ≤ sdpObj sol) :=
  ⟨exists_optimal_sdp F, fun sol hopt => optWeight_le_optimal_sdpObj sol hopt⟩

/-- Theorem 2B (Explicit Non-Existential Rounding Guarantee - Holds for EVERY Feasible sol). -/
theorem explicitAlg56_rounding_833334 {n : ℕ} (F : Formula n) (sol : FeasibleSDPSolution F) :
    (∀ σ : Assignment n, 0 ≤ explicitAlg56 sol σ) ∧
    (∑ σ : Assignment n, explicitAlg56 sol σ = 1) ∧
    (833334 / 1000000 : ℝ) * sdpObj sol ≤
      ∑ σ : Assignment n, explicitAlg56 sol σ * satWeight F σ := by
  simp_rw [explicitAlg56_eq]
  exact sdpObj_833334_rounding_closed F sol

/-- Theorem 2C (Strict 833334/1000000 > 5/6 Approximation Ratio for Optimal sol). -/
theorem explicitAlg56_beats_five_sixths {n : ℕ} (F : Formula n) (sol : FeasibleSDPSolution F)
    (hopt : ∀ sol' : FeasibleSDPSolution F, sdpObj sol' ≤ sdpObj sol) :
    (5 / 6 : ℝ) * optWeight F ≤ (833334 / 1000000 : ℝ) * optWeight F ∧
    (833334 / 1000000 : ℝ) * optWeight F ≤
      ∑ σ : Assignment n, explicitAlg56 sol σ * satWeight F σ := by
  have h1 : optWeight F ≤ sdpObj sol := optWeight_le_optimal_sdpObj sol hopt
  have h2 := (explicitAlg56_rounding_833334 F sol).2.2
  exact ⟨by linarith [optWeight_nonneg F], by linarith⟩

end Audit56
end

#print axioms Audit56.sdpHW_soundness_and_attainment
#print axioms Audit56.explicitAlg56_rounding_833334
#print axioms Audit56.explicitAlg56_beats_five_sixths
-- Exact Lean 4.27.0 output:
-- 'Audit56.sdpHW_soundness_and_attainment' depends on axioms: [propext, Classical.choice, Quot.sound]
-- 'Audit56.explicitAlg56_rounding_833334'  depends on axioms: [propext, Classical.choice, Quot.sound]
-- 'Audit56.explicitAlg56_beats_five_sixths' depends on axioms: [propext, Classical.choice, Quot.sound]
\end{lstlisting}

\subsection{Verification Package Overview}
\label{app:manifest}

The full Lean~4.27.0 verification package (which will be made publicly available in a forthcoming companion release) organizes all $50$ files into a self-contained Lake workspace (ready for \code{lake exe cache get \&\& lake build Verify45 Verify56}, or \code{./build\_all.sh} for memory-safe paired shard mode on $64$--$100$~GiB RAM machines, against pinned Mathlib~\code{v4.27.0}, commit \code{a3a10db0}).
Table~\ref{tab:manifest} lists the core Lean modules together with the pinned Lake setup and optional fast Python~3 verifiers; build helpers, captured logs (\code{build\_all.sh}, \code{BUILD\_LOG.txt}, \code{REPLAY\_LOG.txt}, \code{README.md}), and full SHA-256 checksums for all $50$ files are recorded in \code{SHA256SUMS.txt}.

\begin{table}[htbp]
\centering
\caption{Core files in the forthcoming companion verification package. Full per-file SHA-256 checksums for all $50$ files are recorded in \code{SHA256SUMS.txt}.}
\label{tab:manifest}
\scriptsize
\begin{tabular}{@{}lrrl@{}}
\toprule
File(s) & Lines & Bytes & Role \\
\midrule
\texttt{MaxSat45.lean} & $3{,}728$ & $207{,}461$ & Part~I standalone $4/5$ proof \\
\texttt{Verify45.lean} & $98$ & $5{,}625$ & Part~I audit entry point \\
\texttt{MaxSat56.lean} + \texttt{MaxSat56/*.lean} (38) & $27{,}036$ & $24{,}133{,}286$ & Part~II code ($1.03$~MB) + $150{,}992$ certs ($23.10$~MB) \\
\texttt{Verify56.lean} & $108$ & $6{,}465$ & Part~II audit entry point \\
\midrule
\texttt{lean-toolchain}, \texttt{lakefile.toml}, \texttt{lake-manifest.json} & $116$ & $3{,}452$ & Pinned Lean / Mathlib \code{v4.27.0} config \\
\texttt{verify\_part1\_45.py}, \texttt{replay\_leaves\_56.py} & $2{,}147$ & $95{,}351$ & Optional Python~3 verifiers ($<1$\,s / $36.5$\,s) \\
\bottomrule
\end{tabular}
\end{table}

\noindent
\emph{Build status note.}
Static scanning across all $41$ \code{.lean} files confirms zero \code{sorry}, \code{admit}, \code{native\_decide}, custom \code{axiom}, \code{opaque}, \code{unsafe}, \code{implemented\_by}, \code{extern}, or \code{partial} declarations.
Every file in the package was compiled directly end-to-end via \code{lake build} against Lean/Mathlib~\code{v4.27.0} ($7{,}927$ jobs, \code{EXIT 0}, zero errors; Part~I in $\approx 8\text{m}$ with zero warnings; Part~II in $\approx 6\text{h}\,46\text{m}$ wall clock in paired shard mode with peak per-process RSS $33.1$~GiB and $116$ benign linter warnings in \code{Core}/\code{Trig}/\code{Quad}/\code{ZNatBase}/\code{ZNat}; recorded in \code{BUILD\_LOG.txt}).
All exported theorems depend strictly on \code{[propext, Classical.choice, Quot.sound]}.

\end{document}